\documentclass[numberedappendix,twocolumn,twocolappendix]{openjournal}

\usepackage{latexsym}
\usepackage{graphicx}
\usepackage{amssymb}
\usepackage{longtable}
\usepackage{epsf}
\usepackage{amsmath}
\usepackage{graphicx}
\usepackage{gensymb}

\usepackage[backref=page]{hyperref}
\hypersetup{colorlinks=true,linkcolor=blue,citecolor=blue,filecolor=blue,urlcolor=blue}
\usepackage{cleveref}
\usepackage{bm}		% Bold maths symbols, including upright Greek

\usepackage{orcidlink}

\newcommand{\nhalocuml}{N_{\rm halo}}
\newcommand{\nshell}{N_{\rm shell}}
\newcommand{\nshelli}{N_{\rm shell,i}}
\newcommand{\nhtot}{N_{\rm tot}}
\newcommand{\ngrid}{N_{\rm grid}}
\newcommand{\whalo}{w_{\rm h}}
\newcommand{\nsubcuml}{N_{\rm sub}}

\newcommand{\dz}{{\rm d}z}
\newcommand{\zi}{z_{\rm i}}

\newcommand{\beq}{\begin{eqnarray}}
\newcommand{\eeq}{\end{eqnarray}}
\newcommand{\ben}{\begin{enumerate}}
\newcommand{\een}{\end{enumerate}}
\newcommand{\bit}{\begin{itemize}}
\newcommand{\eit}{\end{itemize}}

\newcommand{\Mhalo}{M_{\rm halo}}
\newcommand{\Msub}{M_{\rm sub}}
\newcommand{\Mhost}{M_{\rm host}}
\newcommand{\Mhaloi}{M_{\rm halo,i}}
\newcommand{\Mh}{M_{\rm h}}

\newcommand{\Mhi}{M^{i}_{\rm h}}

\newcommand{\Mstar}{M_{\star}}
\newcommand{\Mstari}{M^{i}_{\star}}

\newcommand{\tauage}{\tau_{\rm age}}

\newcommand{\thetamah}{\theta_{\rm MAH}}
\newcommand{\thetasfh}{\theta_{\rm SFH}}
\newcommand{\thetadust}{\theta_{\rm dust}}
\newcommand{\thetaburst}{\theta_{\rm burst}}
\newcommand{\thetagal}{\theta_{\rm gal}}
\newcommand{\thetahalo}{\theta_{\rm halo}}
\newcommand{\thetahaloi}{\theta_{\rm halo}^{i}}
\newcommand{\thetassp}{\theta_{\rm ssp}}
\newcommand{\thetasspi}{\theta_{\rm ssp,i}}
\newcommand{\thetacosmo}{\theta_{\rm cosmo}}
\newcommand{\pmerge}{P_{\rm merge}}

\newcommand{\psissp}{\Psi_{\rm ssp}}
\newcommand{\psigal}{\Psi_{\rm gal}}
\newcommand{\psimah}{\Psi_{\rm MAH}}
\newcommand{\psisfh}{\Psi_{\rm SFH}}

\newcommand{\pdfgalhalo}{P(\thetagal\vert\thetahalo)}
\newcommand{\pdfgalsfhhalo}{P(\thetasfh\vert\thetahalo)}
\newcommand{\psipdfgalhalo}{P_{\psigal}(\thetagal\vert\thetahalo)}

\newcommand{\dndhalo}{{\rm d}n/{\rm d\thetahalo}}

\newcommand{\mseff}{\epsilon_{\rm ms}}

\newcommand{\zobs}{z_{\rm obs}}
\newcommand{\tobs}{t_{\rm obs}}

\newcommand{\dMh}{{\rm d}M_{\rm h}}
\newcommand{\dthetahalo}{{\rm d}\thetahalo}
\newcommand{\dMhi}{{\rm d}M^{i}_{\rm h}}
\newcommand{\dMstar}{{\rm d}M_{\star}}

\newcommand{\dndMh}{{\rm d}n/\dMh}
\newcommand{\dndMhi}{{\rm d}n/\dMhi}
\newcommand{\MstarMhpdf}{P_{\Psi}(\Mstar\vert\Mh)}
\newcommand{\MstarMhipdf}{P_{\Psi}(\Mstar\vert\Mh^i)}

\newcommand{\whi}{w_{\rm h}^{i}}
\newcommand{\wstarij}{w_{\star}^{ij}}
\newcommand{\wphotij}{w_{\vec{m}}^{ij}}

\newcommand{\Mstarthetapdf}{P_{\Psi}(\Mstar\vert\thetahalo)}
\newcommand{\Mstarthetaipdf}{P_{\Psi}(\Mstar\vert\thetahalo^i)}

\newcommand{\dndthetahalo}{{\rm d}n/\dthetahalo}
\newcommand{\dndthetahaloi}{{\rm d}n/\dthetahalo^i}

\newcommand{\mstardot}{\dot{M}_{\star}}

\newcommand{\Fburst}{F_{\rm burst}}

\usepackage{xcolor} % enables custom text colors
\definecolor{hpurple}{HTML}{7E16DF}
\definecolor{horange}{HTML}{FFA500}
\definecolor{hred}{HTML}{d62728}

\usepackage{xspace}

\newcommand{\um}{UniverseMachine\xspace}
\newcommand{\diffsky}{{\tt diffsky}\xspace}

\newcommand{\diffstar}{{\tt diffstar}\xspace}
\newcommand{\dsps}{{\tt dsps}\xspace}
\newcommand{\diffhalos}{{\tt diffhalos}\xspace}

\begin{document}

\title{Introducing Diffsky: A Differentiable Model of the Galaxy--Halo Connection\vspace{-1.3cm}}
\shorttitle{Introducing Diffsky}

\author{Gillian D. Beltz-Mohrmann$^{1,2,3\star}$\orcidlink{0000-0002-4392-8920}, Andrew P. Hearin$^{1}$\orcidlink{0000-0003-2219-6852},
Alex Alarcon$^{1,4}$\orcidlink{0000-0001-8505-1269},
Matthew R. Becker$^{1}$\orcidlink{0000-0001-7774-2246},
Peter Behroozi$^{5}$\orcidlink{0000-0002-2517-6446},
Andrew Benson$^{6}$\orcidlink{0000-0001-5501-6008},
Michael Buehlmann$^{1}$\orcidlink{0000-0002-8469-4534},
Suchetha Cooray$^{7}$\orcidlink{0000-0002-9217-1696},
Patricia Larsen$^{1}$,
Kaustav Mitra$^{1}$\orcidlink{0000-0001-8073-4554},
Alan Pearl$^{1}$\orcidlink{0000-0001-9820-9619},
Natália V. N. Rodrigues$^{1}$\orcidlink{0000-0002-5988-335X},
Patrick Wells$^{1}$\orcidlink{0000-0003-0999-2395},
Enia Xhakaj$^{1}$\orcidlink{0009-0006-0366-6037},
Georgios Zacharegkas$^{1}$\orcidlink{0000-0002-2890-6758},
Kumail Zaidi$^{1}$\orcidlink{0000-0002-1163-7790}}

\affiliation{$^1$HEP Division, Argonne National Laboratory, 9700 South Cass Avenue, Lemont, IL 60439, USA}
\affiliation{$^2$Department of Physics, Smith College, Northampton, MA 01060, USA}
\affiliation{$^3$Program in Statistical \& Data Sciences, Smith College, Northampton, MA 01060, USA}
\affiliation{$^4$Institute of Space Sciences (ICE, CSIC), Campus UAB, Carrer de Can Magrans, s/n, 08193 Barcelona, Spain}
\affiliation{$^5$Department of Astronomy and Steward Observatory, University of Arizona, Tucson, AZ 85721, USA}
\affiliation{$^6$Carnegie Observatories, 813 Santa Barbara Street, Pasadena, CA 91101, USA}
\affiliation{$^7$Astronomical Institute, Tohoku University, Aramaki, Aoba-ku, Sendai, Miyagi 980-8578, Japan}

\thanks{$^{\star}$E-mail:gbeltzmohrmann@smith.edu}

\shortauthors{Beltz-Mohrmann, et al.}

%%%%%%%%%%%%%%%%%%%%%%%%%%%%%%%%%%%%%%%%%%%%%%%%%%
\begin{abstract}
We present Diffsky, a differentiable forward model of the spectral energy distributions (SEDs) of cosmological populations of galaxies.
Diffsky is a parametric model for the probabilistic galaxy--halo connection, $P(\thetagal\vert\thetahalo)$: the probability that a dark matter halo with properties $\thetahalo$ hosts a galaxy with properties $\thetagal.$
In this paper, we introduce the Diffsky model, and we describe our framework for optimization and inference using COSMOS and SDSS as example datasets. We also present our methodology for creating synthetic galaxy catalogs; Diffsky can produce mock galaxy catalogs by either populating the merger trees of a cosmological N-body simulation, or by populating a synthetic halo lightcone generated on-the-fly.
Our differentiable implementation in JAX facilitates the use of gradient-based techniques for optimization and inference; our publicly available source code can leverage contemporary GPU supercomputing architectures to make predictions for large galaxy populations in parallel.
Diffsky has been formulated to enable joint, multi-wavelength analyses of multiple galaxy surveys at once, including cross-correlations.
We conclude with an overview of future applications of our model, including mock catalog production for a wide range of cosmology surveys, as well as cosmological parameter inference from the nonlinear regime.

\end{abstract}

%%%%%%%%%%%%%%%%%%%%%%%%%%%%%%%%%%%%%%%%%%%%%%%%%%
\maketitle

\vspace{1cm}

\twocolumngrid

%%%%%%%%%%%%%%%%%%%%%%%%%%%%%%%%%%%%%%%%%%%%%%%%%%
\section{Introduction}
\label{section:intro}
Theoretical models of the relationship between galaxies and the dark matter halos they inhabit play a fundamental role in our understanding of galaxy formation and evolution. Synthetic galaxy catalogs created by models of the galaxy-halo connection have become an essential tool used by cosmological surveys to stress-test analysis pipelines, and to derive robust constraints on cosmology.
Because the physics of galaxy formation is highly nonlinear and spans a large dynamic range of scales, diverse theoretical modeling approaches have been developed to generate mock catalogs that have physically realistic levels of complexity.

One such approach relies on hydrodynamic simulations, which jointly simulate the gravitational evolution of the cosmic density field together with baryonic feedback processes \citep[see][for a contemporary review]{crain_vandevoort_2023_hydro_review}.
Substantial recent computational progress has enabled the creation of hydrodynamic simulations of cosmological volumes with observationally realistic galaxy populations \citep{hernandez-Aguayo_mtng_2023,schaye_etal23_flamingo,frontiere_etal25}.
Although hydrodynamic simulations attempt to model full baryonic physics, different simulations can contain very different subgrid models, leading to wide-ranging results. Furthermore, this approach remains the most computationally expensive method for modeling galaxy formation in a cosmological context.

An alternative approach to navigating the tradeoff between physical realism and computational expense is taken by empirical models such as Subhalo Abundance Matching \citep[SHAM;][]{kravtsov_etal04}, the Conditional Luminosity Function \citep[CLF;][]{Yang2003}, and the Halo Occupation Distribution \citep[HOD;][]{Berlind2002, Berlind2003, Zheng2005}. Empirical models are formulated in terms of simple parameterized scaling relations between halo properties and galaxy properties; these scaling relations can be used to make predictions for the galaxy distribution by directly populating simulated populations of dark matter halos \citep{hearin_etal17_halotools,Yuan2022a,parimbelli_etal26_scipic_lite}, or by building upon fitting functions from analytical halo models \citep{vdb_etal13_clf_paper1,mead_etal21_hmfcode2020,mahony_etal22_halomodel}. Empirical models are computationally inexpensive, enabling accurate reproductions of measurements of galaxy clustering \citep[e.g.,][]{smith_etal22_mxxl_catalog,Vaisakh_etal26_desi_dr2_uchuu_mocks} and lensing \citep[e.g.,][]{zu_mandelbaum_2015,lange_etal26}, and expansive exploration of parameter space through traditional Bayesian MCMCs \citep{parejko_etal13,sinha_etal18,dvornik_etal24_kids_hod}. However, empirical models are typically formulated to predict a single galaxy population with a highly idealized selection function. Their simplified scaling relations may risk model misspecification, which can systematically bias inferences about galaxy formation and cosmology \citep[e.g.,][]{zentner_etal14_assembias,Beltz-Mohrmann2020,Hadzhiyska2020}.

Semi-analytic models \citep[SAMs, e.g.,][]{Kauffmann1999,Baugh1999,Somerville1999,Benson2012} strike a balance between the computational expense of hydro simulations and the simplistic assumptions of empirical models. SAMs do not directly simulate baryonic feedback, but instead make predictions for the large-scale structure of galaxies by solving a coupled system of ODEs. These equations are based on the ``merger trees" which encode the mass assembly of each dark matter halo in a gravity-only N-body simulation \citep{baugh_2006_sam_review,somerville_dave_sam_hydro_review}. SAMs have the capability to make physically-motivated predictions for multi-wavelength galaxy populations across redshift \citep{yung_etal19_jwst_sam,lagos_etal22_shark2,omoruyi_etal26_tng_sam}, and have been used extensively to generate synthetic data for large galaxy surveys \citep{merson_etal13,somerville_etal21_candels_mocks,zhai_etal21_roman_galacticus}. Bayesian exploration of the parameter space of SAMs is typically only computationally practical for a limited subspace of parameters \citep{henriques_etal09_mcmc_munich}, for sufficiently simplified models \citep[e.g.,][]{,van_daalen_etal16}, or by relying on a range of approximations such as using targeted subsamples of halos \citep{roberston_benson_2026}, approximate rescaling techniques \citep{henriques_etal20_lgalaxies2020}, or machine learning emulators trained on a suite of simulations \citep{perez_etal23_camels_sam,robertson_benson_2026_emulated_calibration}.

More recently, empirical models of star formation history (SFH) have emerged as an efficient framework for linking galaxy growth directly to the mass assembly history (MAH) of a halo \citep[e.g.,][]{becker_smad_2015, moster_emerge1,rodriguez_puebla_etal24_empire}. These models are more computationally efficient than most SAMs, and thus the parameter space of these models can be explored via conventional MCMCs, with predictions that can be tuned to jointly match diverse observational constraints \citep[e.g., UniverseMachine,][]{behroozi_etal19,behroozi_etal20_umachine_jwst,wang_richie_etal21_umachine_zoomins}.

In recent years, scientific computing has been reshaped by publicly available software libraries implementing automatic differentiation (autodiff) such as JAX \citep{jax2018github} and PyTorch \citep{Paszke19_pytorch}. These libraries were primarily developed for machine learning applications, but autodiff-based implementations of traditional physical models can leverage the same gradient-based techniques used to optimize neural networks while harnessing the computational gains of GPU-based computing architectures. The effort to programmatically reimplement physical models in autodiff libraries, which we generically refer to as {\em differentiable programming}, has become especially common in cosmology and galaxy formation. Significant advances in differentiable programming have been made in Einstein-Boltzmann solvers \citep{Hahn2024}, cosmological simulations \citep{Jasche2013, Wang2014, Feng2016, Modi2021, pmwd_2022,list_hahn_etal26_discodj_pm_nbody}, hydrodynamics \citep{Horowitz2025,horowitz_etal26_diffhydro_feedback}, halo finding \citep{HorowitzBayer2025}, semi-analytic models \citep{pandya_etal26_sapphire}, HOD models \citep{Horowitz2024}, the halo model \citep{Keruzore2025}, and core cosmology calculations \citep{campagne_etal23_jaxcosmo}.

In this work, we introduce Diffsky\footnote{\url{https://github.com/ArgonneCPAC/diffsky}}, a ground-up reformulation of the galaxy--halo connection implemented in JAX. Diffsky can populate simulated merger trees with galaxy spectral energy distributions (SEDs) across redshift, transforming cosmological N-body simulations into synthetic skies of galaxies. The Diffsky framework has been in development for years, and is comprised of numerous modeling ingredients, including the Diffmah model for halo mass assembly history \citep{Hearin2021}, the Diffstar model of galaxy star formation history \citep{Alarcon2023,Diffstarpop2025}, and the DSPS library of stellar population synthesis \citep{Hearin2023}. Diffsky additionally incorporates several new modeling ingredients presented here for the first time, including models for bursty star formation, dust attenuation, and galaxy merging. Numerous cosmology surveys are already using synthetic galaxy data generated by Diffsky, such as the Rubin Observatory \citep{lsst_science_book, LSST2012, Ivezic2019}, the Dark Energy Spectroscopic Instrument \citep[DESI,][]{DESI2016, abarashi_etal22_desi}, and the Nancy Grace Roman Space Telescope \citep{Spergel2015, Schlieder2024}. The scope of this paper is to introduce the Diffsky model, and to present our methodology for parameter optimization, inference, and mock galaxy catalog generation.

This paper is organized as follows.
In \S\ref{section:model_overview} we give a high-level overview of the model, and in \S\ref{section:model_ingredients} we outline each ingredient in Diffsky used to predict the SED of a galaxy population.
In \S\ref{section:generators} we describe the generative formulation of the model, in which Diffsky galaxies are grafted into a synthetic lightcone of dark matter halos generated on-the-fly.
In \S\ref{section:mocks} we describe our methodology for using Diffsky to produce mock galaxy catalogs by populating cosmological N-body simulations.
In \S\ref{section:fitting_methods} we describe our methodology for optimizing the parameters by fitting to a likelihood function based on observational measurements of photometry. In \S\ref{section:results} we give an example demonstration of using these methods to fit the model to the COSMOS dataset \citep{Weaver2022}, and in \S\ref{section:hmc} we give an example demonstration of gradient-based Bayesian uncertainty quantification.
We discuss the related literature and outline future work in \S\ref{section:discussion}, and conclude in \S\ref{section:conclusion}. Additional technical information appears in several appendices.

%%%%%%%%%%%%%%%%%%%%%%%%%%%%%%%%%%%%%%%%%%%%%%%%%%
\section{Diffsky Model Overview}
\label{section:model_overview}
This section provides a broad overview of the Diffsky modeling framework. Our goal is to sketch the mathematical formulation of the model, and introduce terminology and notation used throughout the paper. We begin in \S\ref{subsec:sps} by outlining the fundamental equation used by Diffsky to predict the spectral energy distribution (SED) of a galaxy.

\subsection{Stellar Population Synthesis Foundation}
\label{subsec:sps}
Diffsky adopts the theoretical framework of stellar population synthesis (SPS) in order to predict the SED of a galaxy from its fundamental properties \citep{Conroy13}. In SPS, the SED of the stellar emission of a galaxy is predicted by summing the contributions from all the stars that have formed throughout the galaxy's assembly history. In this summation, the stars in a galaxy are commonly decomposed as a collection of Simple Stellar Populations (SSPs), defined as a population of stars that formed simultaneously from a homogeneous gas cloud; by definition, all the stars in an SSP have the same age and metallicity. For an SSP with age $\tau$ and metallicity $Z,$ if we denote its SED as $L_{\rm ssp}(\lambda\vert\tau,Z),$ then we can write the composite SED of the stellar emission as

\beq
\label{eq:spsint}
    L_{\rm stell}(\lambda) = M_{\star}\int {\rm d}\tau{\rm d}Z\cdot L_{\rm ssp}(\lambda)\cdot P(\tau,Z),
\eeq
where $M_{\star}$ is the total stellar mass formed. $P(\tau,Z)$ is the probability distribution of SSPs, which integrates to unity so that $P(\tau,Z)$ specifies the weighted contribution of the SSPs to the composite galaxy SED. The quantity $L_{\rm ssp}(\lambda\vert\tau,Z),$ is typically supplied by a stellar library via a finite grid of age $\tau_{\rm i}$ and metallicity $Z_{\rm j},$ for which we adopt the notation $L_{\rm ssp}^{\rm ij}(\lambda).$

The starlight we actually observe is partially obscured by dust within the emitting galaxy; we use $F^{\rm ij}_{\rm dust}(\lambda)$ to denote the fraction of light emitted by each SSP that is transmitted through this dust. With this notation, Eq.~\ref{eq:spsint} becomes:
\beq
\label{eq:seddef}
    L_{\rm gal}(\lambda) = M_{\star}\sum_{\rm ij}P(\tau_{\rm i},Z_{\rm j})\cdot L_{\rm ssp}^{\rm ij}(\lambda)\cdot F_{\rm dust}^{\rm ij}(\lambda).
\eeq
The broadband photometry of a galaxy observed through some filter, $F_{\rm gal},$ can then be calculated by integrating the SED against $T(\lambda),$ the transmission curve of the filter:
\beq
\label{eq:phot}
    F_{\rm gal} = \int {\rm d}\lambda\cdot L_{\rm gal}(\lambda)\cdot T(\lambda).
\eeq

Equations~\ref{eq:seddef}-\ref{eq:phot} are the fundamental equations used by Diffsky to predict the SEDs and photometry of a galaxy population. Our SED prediction pipeline is essentially a collection of modeling ingredients that map physical galaxy properties onto dark matter halos, such that Eq.~\ref{eq:seddef} can be used to transform the halo population into a catalog of synthetic galaxies with SEDs. In \S\ref{subsec:framework}, we give an overview of the mathematical framework of these models, and in \S\ref{section:model_ingredients} we outline each individual ingredient.

\subsection{Parametric and Probabilistic Framework}
\label{subsec:framework}

Diffsky is a fully {\em parametric} model: the evolutionary history of each individual galaxy and halo is completely described by a collection of parameters, $\theta.$ For an individual dark matter halo, the parameters $\thetahalo$ encode the mass assembly history (MAH) of the halo, as well as key features of the orbital and infall history for the case of a subhalo; for an individual galaxy, parameters $\thetagal$ encode the physics of galaxy formation, such as star formation history (SFH), dust, and metallicity; once $\thetahalo$ and $\thetagal$ are specified, the full evolutionary history of the galaxy and halo is completely determined. The properties $\thetagal$ can be used to compute each factor appearing on the right hand side of Eq.~\ref{eq:seddef}, allowing us to map an SED onto each halo.

All of the ingredients of the Diffsky pipeline were formulated to take into account the intrinsic scatter among galaxy properties that exists even for a fixed halo mass assembly history.
Thus, Diffsky is a {\em probabilistic} model: its fundamental quantity is the ``galaxy--halo PDF", $P(\thetagal\vert\thetahalo),$ defining the {\em probability} that a dark matter halo with properties $\thetahalo$ hosts a galaxy with properties $\thetagal.$ The galaxy--halo PDF is itself fully determined by a set of parameters, $\psigal,$ that control how the {\em distribution} of $\thetagal$ changes according to the properties of the underlying dark matter halo; once $\psigal$ is specified, the Diffsky prediction for the statistical distribution of SEDs in a halo population is fully determined. We refer to $\psigal$ as ``population-level parameters", and $\thetagal/\thetahalo$ as ``individual galaxy/halo parameters".

Diffsky is comprised of a collection of component models, each of which has the same parametric and probabilistic structure outlined above. For example, the mass assembly history of each individual halo is described by the Diffmah model \citep{Hearin2021} with parameters $\thetamah;$ once $\thetamah$ is specified, $\Mhalo(t)$ is fully determined. Meanwhile, DiffmahPop is the population-level model associated with Diffmah; DiffmahPop is defined by $P_{\psimah}(\thetahalo\vert\Mhalo,\zobs),$ the probability distribution of $\thetahalo$ of a halo at redshift $\zobs$ with mass $\Mhalo$ at that redshift. 
As a second example, the SFH of each individual galaxy is described by the Diffstar model \citep{Alarcon2023} with parameters $\thetasfh;$ once $\thetamah$ and $\thetasfh$ are specified, $\Mstar(t)$ is fully determined. Meanwhile, DiffstarPop is the population-level model associated with Diffstar \citep{Diffstarpop2025}; DiffstarPop is defined by $P_{\psisfh}(\thetasfh\vert\thetahalo),$ the probability distribution of $\thetasfh$ of a galaxy that resides in a dark matter halo specified by $\thetahalo.$ We maintain these notation and terminology conventions throughout this paper: each component model capturing an aspect of galaxy formation is paired with a ``Pop" companion that specifies its statistical distribution, using $\theta$ and $\psi$ to denote individual and population-level parameters, respectively.

%%%%%%%%%%%%%%%%%%%%%%%%%%%%%%%%%%%%%%%%%%%%%%%%%%
\section{Diffsky Model Ingredients}
\label{section:model_ingredients}
In this section, we outline each individual ingredient of the Diffsky model used to predict the spectral energy distributions (SEDs) of a population of galaxies. Here we aim to give a complete definition of each component model, but in some cases we relegate discussion of additional technical details to the appendices. 

\subsection{Diffmah halo populations}
\label{subsec:diffhalos}
As outlined in \S\ref{section:model_overview}, Diffsky is a probabilistic model for the galaxy--halo PDF, $\pdfgalhalo,$ where $\thetagal$ is the complete set of parameters needed to predict the SED of the galaxy. At the foundation of these predictions is a statistical population of dark matter halos, $P(\thetahalo)$, where each halo is described by parameters $\thetahalo.$ We calculate SEDs for a cosmological population of galaxies with Diffsky by performing the integral
$$P(\thetagal) = \int P(\thetagal | \thetahalo) P(\thetahalo) d\thetahalo.$$

For the halos in the SED predictions, we can use either (a) a population of halos taken from an N-body simulation, or (b) a synthetic halo population generated by a probabilistic model. For applications in which Diffsky is used to create mock galaxy catalogs, we typically use a halo population from a simulation, which requires a pre-processing step in which each simulated halo is fit with a parametric approximation, $\thetahalo$ \citep[Diffmah,][]{Hearin2021}; we discuss this application in \S\ref{section:mocks}. Using a synthetic halo population is a computationally efficient alternative to using simulated halos, and for this purpose we have recently developed the Diffhalos library \citep{Zacharegkas2026}; see \S\ref{section:generators} for a discussion of the generative formulation of Diffsky based on halo populations generated with Diffhalos.

In the remainder of this section, we assume the existence of a halo population with parameters $\thetahalo,$ and we define each model ingredient used to probabilistically map $\thetagal$ onto the halo population.

\subsection{Star formation history}
\label{subsec:sfh}

In stellar population synthesis, the star formation history (SFH) of a galaxy influences the SED predicted with Eq.~\ref{eq:seddef} through $P(\tauage\vert \tobs),$ the PDF of stellar ages $\tauage$ at the time of observation, $\tobs.$ For a given SFH, $\mstardot(t)$, the stellar age CDF, $P(<\tauage),$ can be calculated by integrating the SFH:
\beq
\label{eq:stellaragepdf}
P(<\tauage\vert \tobs) = \frac{1}{\Mstar(\tobs)}\int_{\tobs-\tauage}^{\tobs}{\rm d}t'\mstardot(t').
\eeq
The stellar age PDF appearing in Eq.~\ref{eq:seddef} can then be calculated by a finite difference of the CDF evaluated at the edges of the bins in $\tauage.$

In Diffsky, we decompose predictions for $P(\tauage)$ into short-timescale ($\sim$Myr) and long-timescale ($\sim$Gyr) components. For the long-timescale component, we use Diffstar, an SFH model in which $\mstardot(t)$ is calculated in terms of dark matter halo mass assembly and star formation efficiency; Diffstar is a parametric model for $\mstardot(t),$ and so when calculating the SED of a Diffstar galaxy, we use Eq.~\ref{eq:stellaragepdf} to calculate $P_{\rm SFH}(\tauage)$ from $\mstardot(t).$

For the short-timescale component, we use Diffburst \citep{Zacharegkas_etal25}, a model that directly parameterizes the distribution $P_{\rm burst}(\tauage)$ that arises from a period of bursty star formation shortly before $\tobs.$ We combine the short- and long-timescale components to formulate the full stellar age distribution, $P_{\rm gal}(\tauage)$:
\begin{equation}
\label{eq:stellaragepdf_composite}
\begin{split}
P_{\rm gal}(\tauage\vert\tobs) &= \Fburst\cdot P_{\rm burst}(\tauage) \\
& + (1-\Fburst)\cdot P_{\rm SFH}(\tauage\vert\tobs).
\end{split}
\end{equation}
In Eq.~\ref{eq:stellaragepdf_composite}, $\Fburst$ is the fractional contribution of the bursting population to the total stellar mass at the time of observation.
We discuss the Diffstar model in \S\ref{subsec:diffstar}, and the Diffburst model in \S\ref{subsec:diffburst}.

The Diffsky SFH model includes an additional ingredient for rapid quenching: an abrupt shutdown of star formation activity shortly before the time of observation. Our model for rapid quenching is a parametric family of modifications to $P_{\rm gal}(\tauage)$ that remove young stars from the PDF. We discuss our rapid quenching model in \S\ref{subsec:diffquench}.

The Diffsky SFH model alone describes only the {\em in situ} stellar content of a galaxy,
but does not account for {\em ex situ} stellar content due to galaxy merging.
We model the effects of merging with Diffmerge, described in \S\ref{subsec:diffmerge}.

\subsubsection{Long-timescale SFH}
\label{subsec:diffstar}

We adopt the Diffstar model to connect the galaxy SFH to the MAH of its underlying dark matter halo \citep{Alarcon2023}. In the physical framework underlying Diffstar, baryonic matter becomes available for star formation at a rate determined by the growth rate of the dark matter halo:
\beq
\label{eq:dmgasdt}
M_{\rm g}^{\rm acc}(t) = f_{\rm b}\, \Mhalo(t).
\eeq

\begin{figure}
\includegraphics[width=8cm]{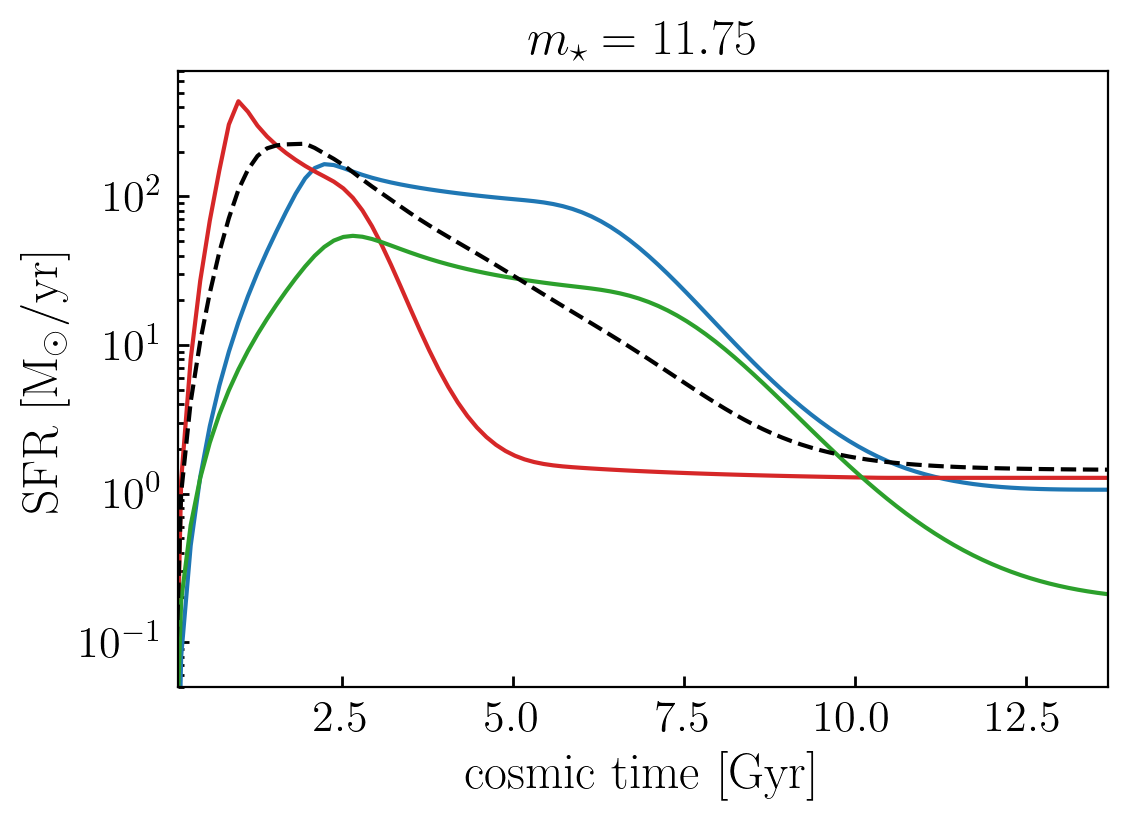}
\includegraphics[width=8cm]{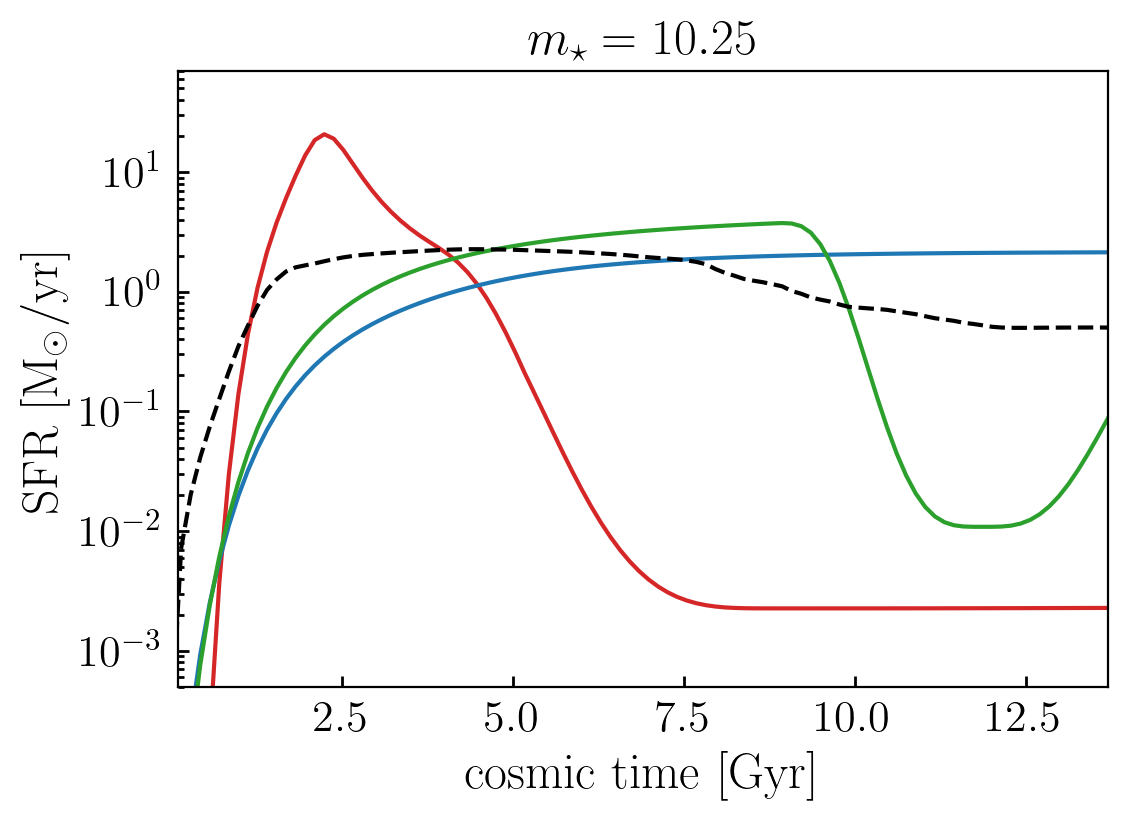}
\includegraphics[width=8cm]{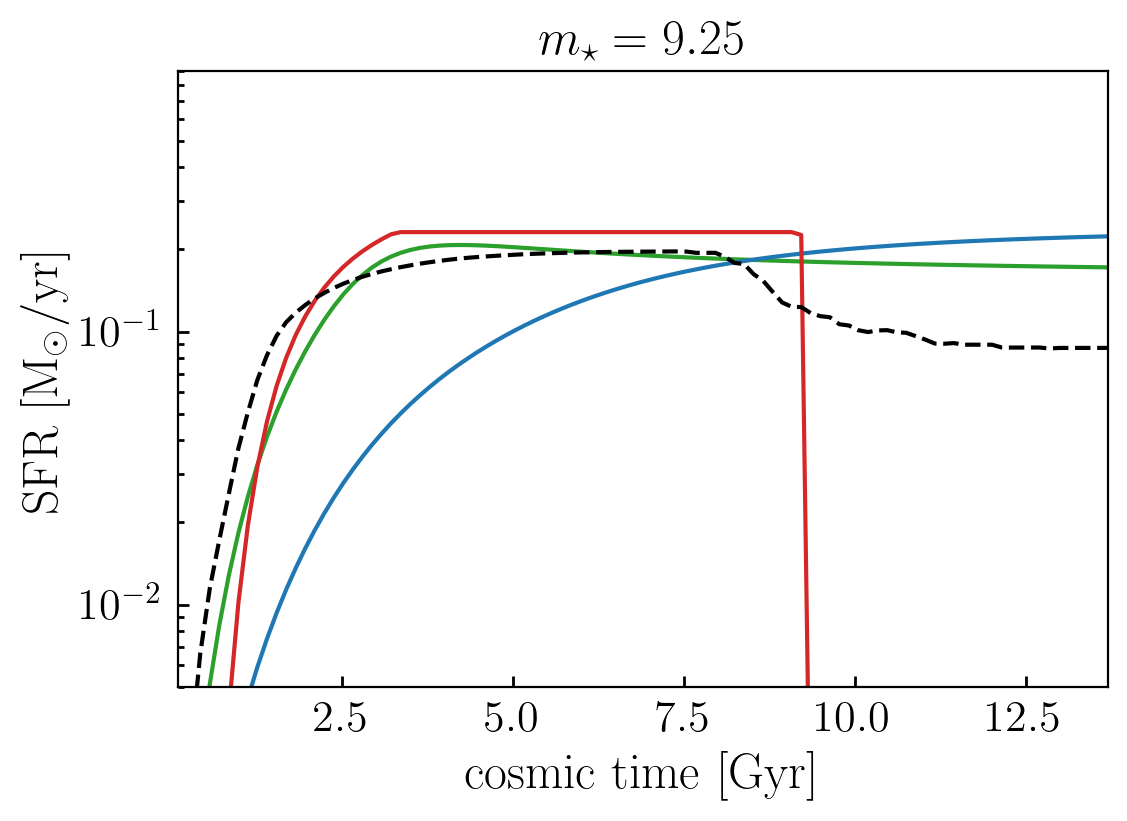}
\caption{{\bf Examples of the diversity of star formation histories generated by DiffstarPop.} Each panel shows star formation rate (SFR) on the vertical axis as a function of cosmic time on the horizontal. The title of each panel indicates the stellar mass of the galaxy sample at $z=0.$ Each dashed black curve shows the average SFH for the sample. The blue, green, and red solid curves in each panel show the SFH of individual example galaxies.}
\label{fig:sfh}
\end{figure}

In Eq.~\ref{eq:dmgasdt}, $f_{\rm b}$ is the cosmic baryon fraction, $M_{\rm g}^{\rm acc}(t)$ is the accretion history of baryonic mass, and $\Mhalo(t)$ is the halo MAH. Once a parcel of gas falls into the dark matter halo, only a fraction of the accreted material ever transforms into stars. In Diffstar, this fraction is denoted by $\mseff,$ and we assume a parametric form for $\mseff(\Mhalo),$ the star formation efficiency function of ``main sequence" galaxies that never experience any quenching:
\beq
\label{eq:mssfr}
\mstardot(t)=\mseff(\Mhalo(t)) \times M_{\rm g}^{\rm acc}(t).
\eeq

In addition to main sequence star formation efficiency, Diffstar includes additional parametric freedom to capture a possible long-timescale quenching event, in which the SFH is shut down for a sustained, Gyr-timescale period, and possibly rejuvenated thereafter. There are a total of 8 parameters $\thetasfh$ that control the shape of $\mstardot(t)$ for each individual Diffstar galaxy. We refer the reader to \citet{Alarcon2023} for more information about Diffstar.

DiffstarPop is the population-level model that defines $P(\thetasfh\vert\thetahalo),$ the probability that a galaxy with parameters $\thetasfh$ resides in a dark matter halo specified by $\thetahalo.$ DiffstarPop has parameters $\psisfh$ that determine the shape of this PDF, which is assumed to be a two-component Gaussian, in which the mean and covariance vary with $\thetahalo$ according to parameterized scaling relations \citep[for details, see][]{Diffstarpop2025}.
In Figure~\ref{fig:sfh}, we show a few example star formation histories generated by DiffstarPop.
The label at the top of each figure shows the stellar mass at $z=0$ of the sample of galaxies in the panel.
The black dashed lines show the average SFH for each sample, while the solid blue, green, and red curves show the SFH for a few individual example galaxies; the figure illustrates the diversity of smooth growth, quenching, and rejuvenation possibilities within DiffstarPop.

\subsubsection{Short-timescale SFH}
\label{subsec:diffburst}

We model the contribution of short-timescale bursts to the SED by directly parameterizing $P_{\rm burst}(\tauage\vert\thetaburst),$ the stellar age PDF associated with the recent star formation history.
In Diffburst, $P_{\rm burst}(\tauage)$ is modeled as a clipped Gaussian\footnote{In detail we use a triweight Gaussian: a degree-6 polynomial with rational coefficients tuned to approximate a Gaussian distribution, but vanishing at $x=\pm3\sigma$, with vanishing derivatives \citep[see][Appendix E]{hearin_etal21_shamnet}.}
centered at the parameter $\tau_\mathrm{peak}$; a second parameter $\tau_\mathrm{max}$ defines the upper bound of the support. Diffburst is thus a 3-parameter model with $$\thetaburst=\{F_{\rm burst},\tau_\mathrm{peak},\tau_\mathrm{max}\}.$$ 

Note that the Diffburst formulation captures not just a single burst event, but the entire history of recent bursty activity over the range of timescales $\tauage<\tau_\mathrm{max}.$ The stellar age PDF, $P(\tauage),$ is the quantity that directly appears in Eq.~\ref{eq:spsint}; by formulating Diffburst as a direct parameterization of $P_{\rm burst}(\tauage),$ we capture the effect of rapid SFH variations across a range of timescales, but eliminate the need to compute a finely time-stepped SFH integral in Eq.~\ref{eq:stellaragepdf}, which can be costly for large galaxy populations.
See \citet{Zacharegkas_etal25} for a complete technical description of Diffburst.

\begin{figure*}
  \centering
  \begin{tabular}{@{}cc@{}}
    \includegraphics[width=1\columnwidth]{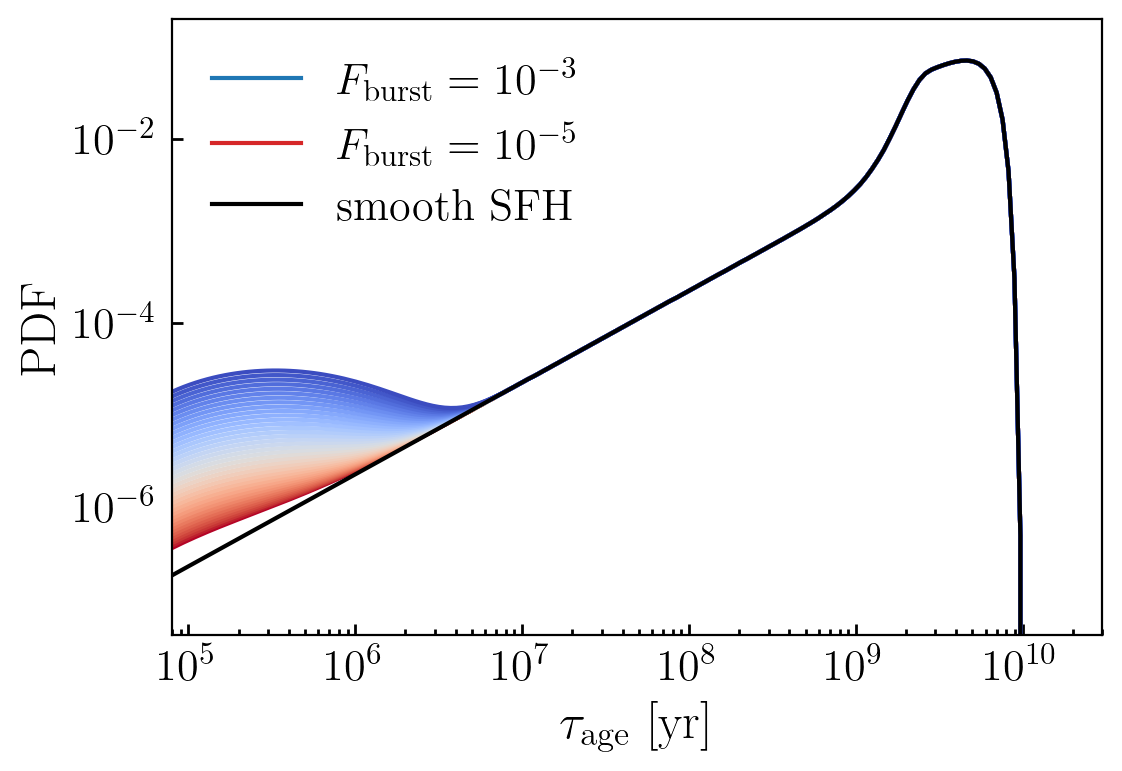} &
    \includegraphics[width=1\columnwidth]{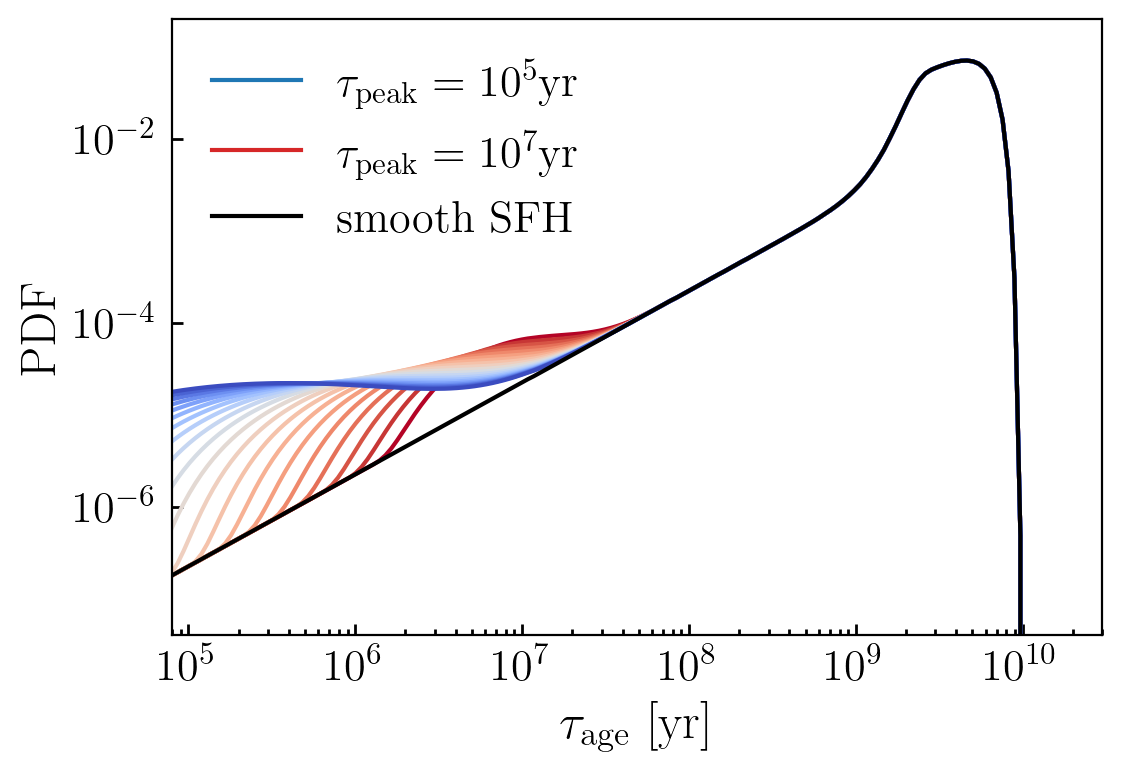} \\
    \includegraphics[width=1\columnwidth]{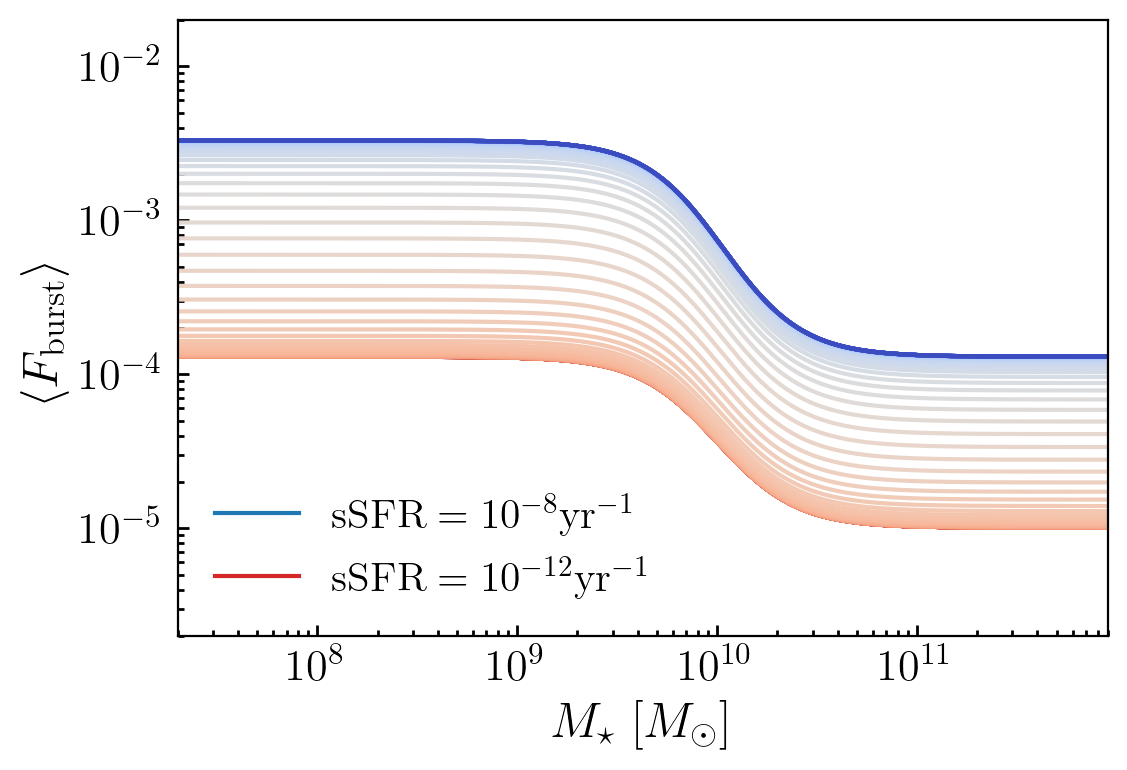} &
    \includegraphics[width=1\columnwidth]{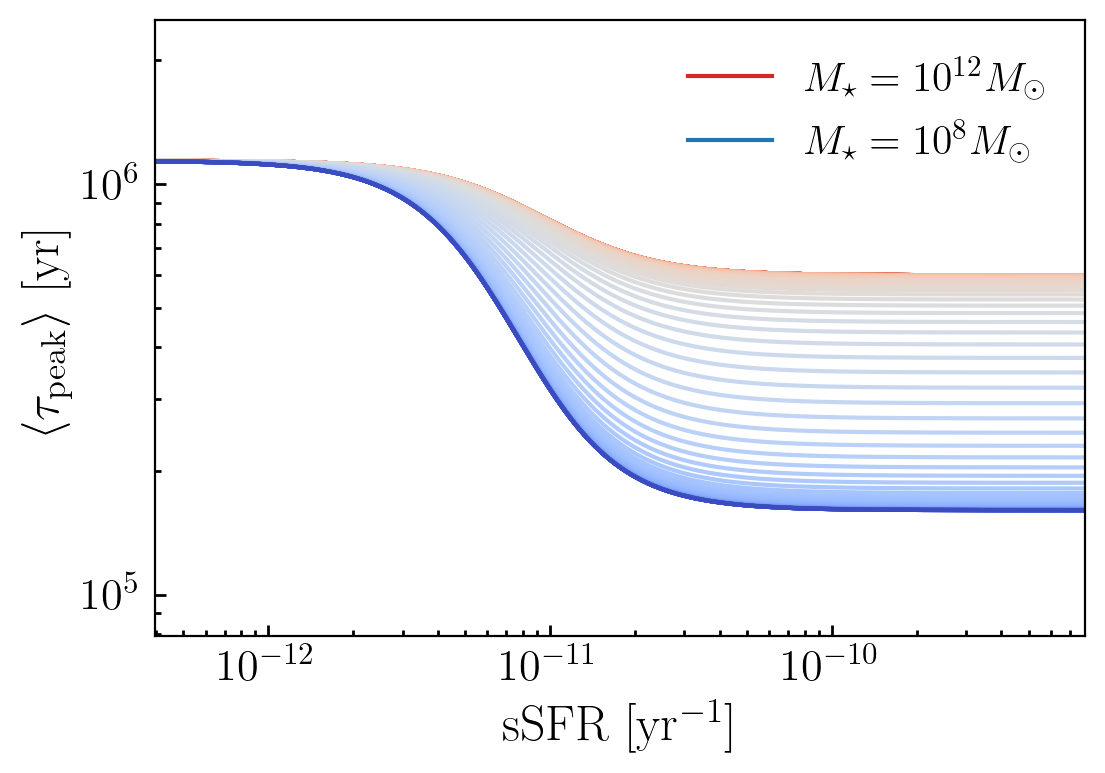}
  \end{tabular}
  \caption{{\bf Illustration of DiffburstPop.} The top panels show the distribution of stellar ages, $P(\tauage),$ for individual galaxies with different values of the Diffburst model parameters; the black curve in each panel shows $P(\tauage)$ for a typical Diffstar galaxy without a burst. The top left panel shows $P(\tauage)$ for galaxies with different values of $F_{\rm burst}$, and the top right panel shows the effect of $\tau_{\rm peak}$ on $P(\tauage)$. The bottom panels show how $\langle F_{\rm burst}\rangle$ and $\langle\tau_{\rm peak}\rangle$ vary with $\Mstar$ and sSFR for a particular choice of DiffburstPop parameters $\Psi_{\rm burst}.$ See text for additional details.}
  \label{fig:burstiness}
\end{figure*}

DiffburstPop is the population-level model that defines how the PDF of $\thetaburst$ varies with galaxy and halo properties. Each parameter in $\thetaburst$ is modeled to have joint dependence upon stellar mass and specific star formation rate (sSFR); this dependence is captured through the dependence of the mean relation, $\langle\thetaburst\vert\Mstar,{\rm sSFR}\rangle,$ which we model using a composition of sigmoid functions to flexibly capture smooth, bounded nonlinear dependence. We assume lognormal scatter in $F_{\rm burst}$, and no scatter in $\tau_\mathrm{peak}$ or $\tau_\mathrm{max}.$

Figure~\ref{fig:burstiness} illustrates the basic features of Diffburst and DiffburstPop. The top two panels show $P(\tauage),$ the distribution of stellar ages, for different individual galaxies; the black curve in each panel shows $P(\tauage)$ calculated from the SFH of a typical Diffstar galaxy without a burst. The top left panel shows $P(\tauage)$ for individual galaxies with different values of $F_{\rm burst}$, with color-coding as indicated in the legend; a galaxy with a larger value of $F_{\rm burst}$ has a greater proportion of young stars that contribute to its SED. The top right panel shows $P(\tauage)$ for individual galaxies with different values of $\tau_{\rm peak}$, color-coded such that bluer curves correspond to galaxies with a recent short-timescale burst, and redder curves show galaxies with a longer-timescale burst that terminated in the recent past \citep[i.e., ``post-starburst" galaxies,][]{french21_post_starburst_review}. The bottom two panels of Figure~\ref{fig:burstiness} show example behavior of the DiffburstPop model for a population of galaxies; in both bottom panels, we select a particular choice for $\Psi_{\rm burst}$ to illustrate the basic behavior of the model, but we note that our parameterization has flexibility to capture a wide range of smooth dependence upon $\Mstar$ and sSFR. The bottom left panel shows $\langle F_{\rm burst}\rangle,$ the average value of $F_{\rm burst}$ plotted as a function of stellar mass, with different colored curves showing $\langle F_{\rm burst}\rangle$ for galaxies with different values of sSFR. The bottom right panel shows $\langle \tau_{\rm peak}\rangle,$ the average value of $\tau_{\rm peak}$ as a function of sSFR, with different colored curves showing $\langle \tau_{\rm peak}\rangle$ for galaxies with different values of $\Mstar.$

Following Eq.~\ref{eq:stellaragepdf_composite}, DiffburstPop assumes a bimodal population of galaxies: a fraction $P_{\rm burst}$ with a recent burst, and a remaining fraction $(1-P_{\rm burst})$ for which there is no contribution to the stellar age PDF from burstiness. The $\Mstar$- and sSFR-dependence of $P_{\rm burst}$ is modeled with the same flexible functional forms used to capture $\langle F_{\rm burst}\vert\Mstar sSFR\rangle$ and $\langle\tau_{\rm peak}\vert\Mstar,sSFR\rangle$.

\subsubsection{Rapid Quenching}
\label{subsec:diffquench}

The Diffsky parameterization of galaxy SFH also includes flexibility to capture {\em rapid quenching}, i.e. a sudden shutdown of star formation activity, such as in satellite galaxies that have recently experienced a major halo merger.
To capture this effect, we introduce a single parameter, $\tau_{\rm rq},$ to control the sudden quenching of satellite galaxies.
$\tau_{\rm rq}$ sets a floor in the age of the stellar population in the galaxy, such that $P(\tauage<\tau_{\rm rq})=0.$
$\tau_{\rm rq}$ has a smooth monotonic scaling with $\pmerge$, the probability of satellite galaxy merging.
(The quantity $\pmerge$ is calculated by Diffmerge, which we describe in \S\ref{subsec:diffmerge}.)
Thus, satellite galaxies that are more likely to merge have a larger value of $\tau_{\rm rq}$, and thus are more quenched.
Our implementation of rapid quenching is analogous to that of Diffburst, in the sense that the behavior of the model is defined directly on the distribution of stellar ages, rather than on the galaxy SFH.
This simple model is able to capture the effects of satellite-specific quenching, and provides an extra degree of freedom for controlling the stellar age and color of the ex-situ contribution to the galaxy SED.

\newpage

\subsection{Merging}
\label{subsec:diffmerge}
The model components outlined above in~\S\ref{subsec:sfh} describe only the {\em in situ} stellar content of a galaxy.
We model {\em ex situ} SFH (and its subsequent effects on the galaxy SED) with Diffmerge, a differentiable model of satellite galaxy merging, which we introduce for the first time in this work.
The root quantity in Diffmerge is $\pmerge(\tobs),$ the probability that a satellite galaxy has merged with its associated central galaxy at time $\tobs.$
For satellite galaxies, the quantity $\pmerge$ is calculated as a smooth, monotonically increasing function of time, so that at any given time, $0\leq \pmerge\leq1;$ for centrals, $\pmerge\equiv0.$

\begin{figure}
\includegraphics[width=\columnwidth]{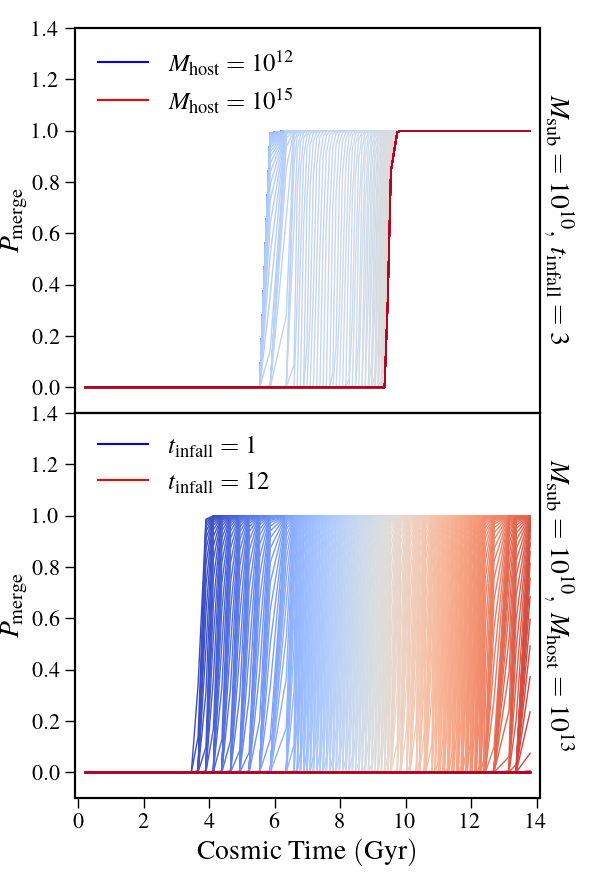}
\caption{{\bf Illustration of Diffmerge.} Each panel shows the merging probability, $\pmerge$ for a satellite galaxy as a function of cosmic time. The top panel shows $\pmerge$ for a subhalo with an infall time of 3 Gyr, and a mass at infall time of $10^{10} \rm{M}_\odot$, for a range of host halo masses between $10^{12}$ and $10^{15}\rm{M}_\odot$ at infall time. The bottom panel shows $\pmerge$ for a subhalo with a mass at infall time of $10^{10} \rm{M}_\odot$ that fell into a host halo of mass $10^{13} \rm{M}_\odot$, for a range of infall times between 1 and 12 Gyr. \vspace{4pt}}
\label{fig:pmerge_example}
\end{figure}

For any individual satellite galaxy, the behavior of $\pmerge(\tobs)$ depends on the time of subhalo infall $t_\mathrm{infall}$, as well as the masses of the sub- and host halos at the time of infall.
In Figure~\ref{fig:pmerge_example} we show an example of how the merging probability depends on cosmic time, infall time, subhalo mass, and host halo mass. When a satellite merges with its associated central, the satellite deposits $\pmerge\cdot\Mstar$ into the central, and the {\em abundance weight} of the satellite is reduced by a multiplicative factor of $(1-\pmerge)$ (see Appendix~\ref{appendix:opt_details} for details). Similarly, the SED of the central receives a differentiable contribution from the merging satellite, $\pmerge\cdot L_{\rm sat}(\lambda).$ In applications of gradient descent and inference, the quantity $\pmerge$ is continuously valued, but when using Diffsky to create a synthetic galaxy catalog, we use a stochastic Monte Carlo realization of the model, so that $\pmerge$ only takes on values 0 or 1 (see \S\ref{section:mocks} for further discussion of making mocks with Diffsky).

Many subhalos/satellites fall into a larger host halo at earlier times, and then at later times their host falls into another, more massive halo; this phenomenon is generally referred to as ``satellite pre-processing", and it can have a significant influence on the SFH of the satellite \citep{wetzel_etal15_preprocessing}.
The Diffmerge model accounts for pre-processing effects by incorporating two successive rounds of merging: if a satellite galaxy is within a sub-subhalo, it can first merge with its parent halo's central galaxy before merging with its ultimate host halo's central galaxy. See Appendix~\ref{appendix:merging} for additional technical details about Diffmerge.

\subsection{Metallicity}
\label{subsec:metallicity}
\begin{figure}
\includegraphics[width=\columnwidth]{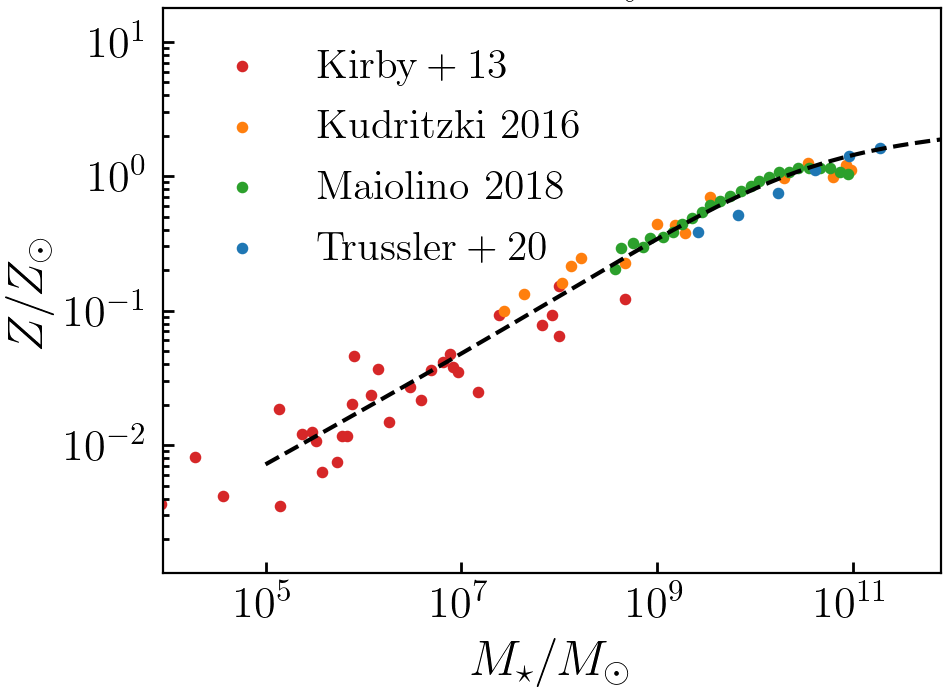}
\caption{{\bf Mass-metallicity scaling relation}. The dashed black curve shows predictions at $z=0$ of the default metallicity model in Diffsky. The mean stellar metallicity is plotted on the y-axis as a function of stellar mass; scattered points show a compilation of observational measurements as indicated in the legend.}
\label{fig:mzr_example}
\end{figure}

The stellar metallicity of a galaxy reflects its assembly history, with metals formed over time through stellar nucleosynthesis and returned to the interstellar medium via stellar winds and supernovae. In stellar population synthesis, the SED of a galaxy depends upon its full metallicity distribution function (MDF), $P_{\rm met}(\tauage, Z),$ which in general presents joint dependence upon stellar age, as in Eq.~\ref{eq:seddef}. Diffsky includes several parametric models for the MDF. In the simplest class of models in the library, the MDF is a lognormal distribution centered about a median relation defined by $\langle Z\vert\Mstar,z\rangle;$ Diffsky additionally includes formulations in which stellar metallicity accumulates through a sequence of star formation episodes that each make a mass-weighted contribution centered at  $\langle Z\vert\Mstar(z)\rangle.$ Figure~\ref{fig:mzr_example} shows the mass-metallicity relation at $z=0$ of the default lognormal model used in this work, which we have calibrated to a compilation of publicly available measurements of gas-phase metallicity \citep{kirby_etal13_mass_metallicity,kudritzki_etal16,maiolino_mannucci_2019,trussler_etal20}.

\subsection{Dust Attenuation}
\label{subsec:dust}
A typical galaxy contains dust in its interstellar medium (ISM) that absorbs a portion of its starlight,
accounted for in Eq.~\ref{eq:seddef} by $F_{\rm dust}(\lambda)\equiv 10^{-0.4A(\lambda)}$, where $A(\lambda)$ is the {\it attenuation curve} that encodes dust absorption. To model this attenuation curve, we use essentially the same functional form as in \citet{Noll2009}:
\begin{equation}
A(\lambda) = A_{\rm V} [k(\lambda) + D_{UV}(\lambda)] (\lambda / \lambda_V)^\delta.
\end{equation}
The term $k(\lambda)$ is a sigmoid-based fitting function that we have tuned to reproduce the same reddening curve used in \citet{Noll2009}, and which agrees with the attenuation curve from \citet{Calzetti2000} at long wavelengths and with \citet{Leitherer2002} at short wavelengths.
The function $D_{UV}(\lambda)$ is a Drude profile used to approximate the UV bump centered at $2175 \AA$.

It is natural to expect that the physical characteristics of dust surrounding young stars are distinct from the rest of the interstellar medium \citep[e.g.,][]{charlot_fall2000}. In the Diffdust model, we account for this possibility through $A_{\rm V}(\tauage),$ a stellar age-dependent $A_{\rm V}$, where we use a sigmoid function to smoothly transition the value of $A_{\rm V}(\tauage)$ from distinct asymptotic values for young and old stars; the difference between $A_{\rm V}$ for young and old stars is set by the Diffdust parameter $\Delta^{A_{\rm V}}_{\tau}$. When calculating SEDs in the presence of $\tauage$-dependent dust, for each SSP template in the summation appearing in Eq.~\ref{eq:seddef}, we apply an attenuation curve defined at the midpoint of the stellar age bin, $\tau_{\rm i}.$

It is of course possible that the starlight we observe in a given galaxy may \textit{not} happen to pass through any attenuating clumps of dust along the sightline between the stars and our telescope.
In our model, we encode this possibility via $F_\mathrm{uno},$ the fraction of \textit{unobscured} sightlines through the galaxy \citep{Lower2020, Lower2022, Lower2023}. The effect of $F_\mathrm{uno}$ on the dust attenuation is defined in Eq.~\ref{eq:funo} below:
\begin{equation}
\label{eq:funo}
F_{\rm dust}(\lambda) = F_\mathrm{uno} + (1-F_\mathrm{uno})10^{-0.4A(\lambda)}
\end{equation}

The Diffdust model thus contains four free parameters, $\thetadust$, that control the dust attenuation function, $F_{\rm dust}(\lambda)$: the parameter $F_\mathrm{uno}$ controls the unobscured fraction, $A_{\rm V}$ sets the normalization of the attenuation curve, $\delta$ modifies the power-law slope of the UV end of the curve, and $\Delta^{A_{\rm V}}_{\tau}$ controls the strength of the age-dependence of $A_{\rm V}(\tauage).$

DiffdustPop is the population-level model that specifies how the probability distribution of $\thetadust$ varies with galaxy/halo properties.
Briefly, in DiffdustPop we assume parameterized scaling relationships for the average value of each parameter in $\thetadust$ as a function of sSFR and stellar mass. For example, we use a sigmoid-based parametric model for $\langle\delta\vert M_{\star},{\rm sSFR}\rangle,$ and likewise for  $F_\mathrm{uno}.$ We assume the parameter $\Delta^{A_{\rm V}}_{\tau}$ is the same for all galaxies. And for $A_{\rm V},$ our scaling relation includes an additional sigmoid-type dependence upon redshift, $\langle A_{\rm V}\vert M_{\star},{\rm sSFR}, z\rangle.$ For the PDF of $\thetadust,$ we assume a simple scatter model centered about each average scaling relation, using lognormal scatter for $F_{\rm uno}$ and $A_{\rm V},$ uniform scatter in $\delta,$ and zero scatter in $\Delta^{A_{\rm V}}_{\tau}$.

\begin{figure}
\includegraphics[width=\columnwidth]{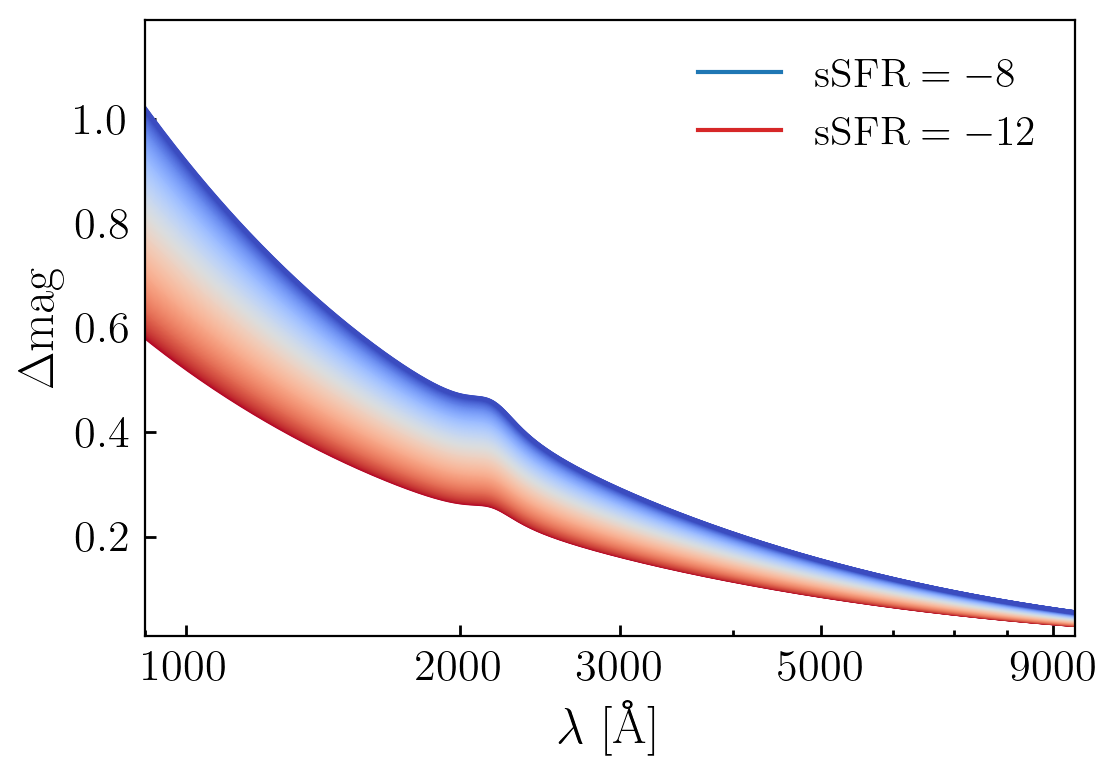}
\caption{{\bf Population-level model of dust attenuation.} Each curve shows the attenuation of galaxy magnitude as a function of wavelength; positive values of the y-axis correspond to stronger attenuation. Each curve is labeled according to specific star formation rate, ${\rm sSFR\equiv SFR/M_{\star}},$ with the reddest (bluest) curves showing attenuation curves for galaxies with the smallest (largest) values of sSFR. Predictions of the default DiffdustPop parameters are shown here; the model additionally has smooth, flexible dependence upon stellar mass, redshift, and stellar age.}
\label{fig:dust_att}
\end{figure}

In Figure~\ref{fig:dust_att}, we show an illustration of the behavior of DiffdustPop: each curve shows the change in galaxy magnitude due to dust attenuation as a function of wavelength (where larger changes in magnitude correspond to stronger attenuation). Redder lines show attenuation curves for galaxies with smaller values of specific star formation rate (sSFR), while bluer lines represent galaxies with larger values of sSFR.

\subsection{Simple Stellar Population Model}
\label{subsec:SSP}
To predict galaxy photometry with Stellar Population Synthesis (SPS), we can see from Eq.~\ref{eq:seddef}-\ref{eq:phot} that the SEDs of the Simple Stellar Population (SSPs) play a fundamental role: in SPS, galaxy photometry is calculated via a PDF-weighted sum of the photometry of the SSPs. We use the {\tt python-fsps} interface to FSPS \citep{conroy_gunn_white_2009_fsps1,conroy_gunn_2010_fsps3} to generate our SSP library; in this paper, we select a fiducial choice of isochrones from MIST \citep{dotter_2016_mist,choi_etal_2016_mist}, a Kroupa IMF \citep{kroupa_2001_imf}, and the C3K spectral library \citep{conroy_etal14_c3k}. The contribution to our SSP SEDs from nebular emission comes from the Cloudy photoionization grids presented in \citet{byler_etal17}, selecting a fixed choice of ionization parameter $\log U_0=-2$ and gas-phase metallicity $Z_{\rm gas}$ set to solar metallicity.\footnote{See \url{https://halos.as.arizona.edu/suchethacooray/dsps_ssp/} for a publicly available compilation of SSP SEDs generated for use with DSPS and Diffsky.}

\begin{figure}
\includegraphics[width=\columnwidth]{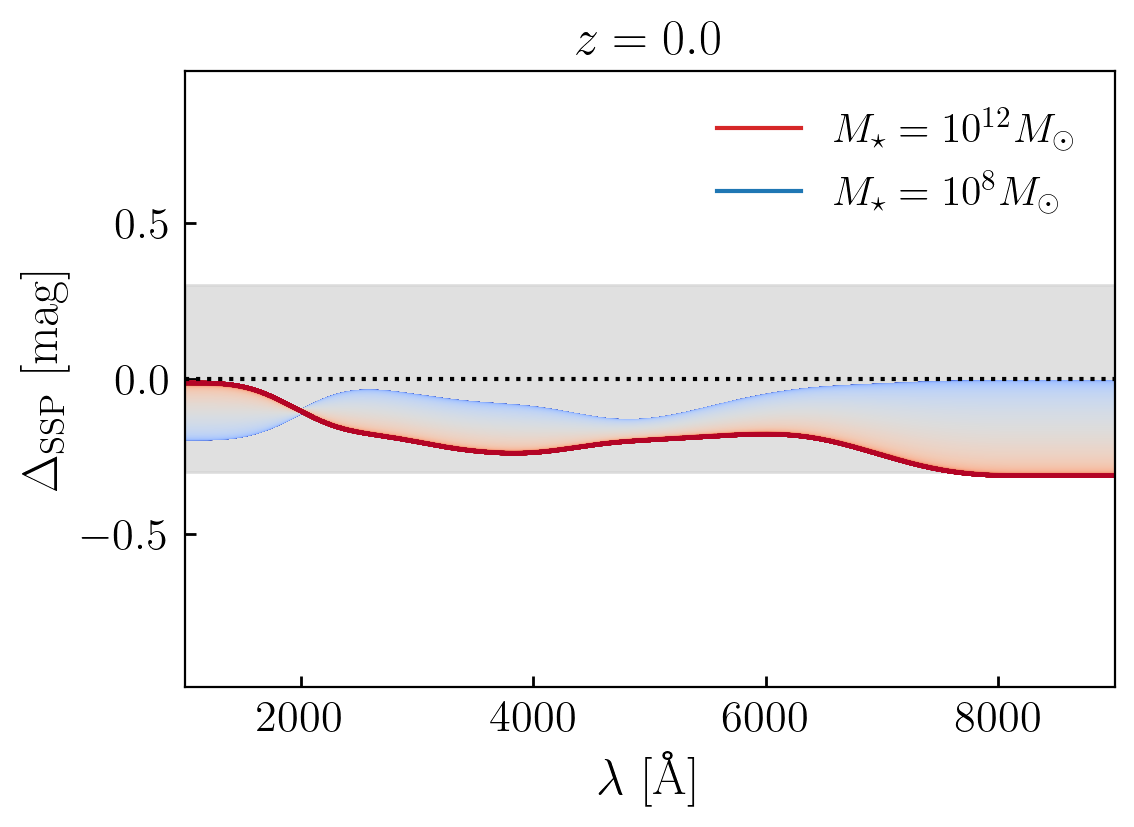}
\caption{{\bf SSP error model}. Each curve shows a smooth function $\Delta_{\rm SSP}(\lambda)$ that defines a modification to the SED of our assumed Simple Stellar Population (SSP), as in Eq.~\ref{eq:ssp_err_singlegal}. The black dotted line centered at zero corresponds to unmodified SSPs, and the gray band shows the $\pm0.3$mag region. Curves of different colors show SSP modifications in galaxies of different stellar mass, as indicated in the legend. The figure illustrates the flexibility of the population-level model by showing a randomly selected set of parameters $\psissp$ controlling the shape of the curves $\Delta_{\rm SSP}(\lambda\vert M_{\star},z)$. The figure shows curves at $z=0$ only, but the parameters $\psissp$ also capture smooth, possibly non-monotonic dependence on redshift.}
\label{fig:ssp_err}
\end{figure}

\begin{table*}
    \centering
    \begin{tabular}{ c c c c c }  
        Quantity & Individual Model & Individual Parameters & Population Model & Population-level Parameters \\
        \hline \hline     
        Halo Mass Assembly History & Diffmah & $\thetamah$ & Diffhalos & $\Psi_{\rm MAH}$ \\
        Long-timescale SFH & Diffstar & $\thetasfh$ & DiffstarPop & $\psisfh$ \\
        Short-timescale SFH & Diffburst & $\thetaburst$ & DiffburstPop & $\Psi_{\rm burst}$ \\
        Rapid quenching & --- & $\tau_{\rm rq}$ & (No pop-level variance) & --- \\
        Merging & Diffmerge & $\theta_{\rm merge}$ & (No pop-level variance) & --- \\
        Metallicity & --- & ${\rm Z}$ & Lognormal variance & $\Psi_{\rm Z}$ \\
        Dust Attenuation & Diffdust & $\thetadust$ & DiffdustPop & $\Psi_{\rm dust}$ \\
        Simple Stellar Population & --- & $\thetassp$ & Lognormal variance & $\psissp$ \\
        \hline \hline  
    \end{tabular}  
    \caption{\textnormal{{\bf Summary of individual and population-level parameters used in Diffsky.} The first column lists the different galaxy-halo connection ingredients included in Diffsky. The second column lists the name of the component used to model each physical quantity. The third column lists our notation for the parameter(s) that the component model maps onto each individual galaxy/halo. Many ingredients in Diffsky include intrinsic variance in the mapping of the parameters $\theta$ onto individual halos; the fourth column lists the name of the population-level model associated with such variance, and the final column lists our notation for the parameters specifying this population-level variance. A few Diffsky ingredients are deterministic, and thus do not have population-level variance, and a few component models have no special name.}}
    \label{table:notation}
\end{table*}

Because the choice of SSP SED grid significantly affects downstream results \citep[e.g.,][]{Jones2025,stoyanova_etal26_ssp_uncertainty}, Diffsky photometry predictions incorporate an additional component to capture systematic uncertainty in SSPs. At the level of individual galaxies, our SSP error model is based on a fitting function with parameters $\thetassp$ that captures a smooth, $\lambda$-dependent change to the rest-frame SEDs:
\beq
\label{eq:ssp_err_singlegal}
L'_{\rm SSP}(\lambda) \equiv (1+\Delta_{\rm SSP}(\lambda))\cdot L_{\rm SSP}(\lambda).
\eeq
We define the function $\Delta_{\rm SSP}(\lambda)$ by its evaluation at a set of 6 control points in $\lambda$ spanning NUV--NIR; our interpolation kernels are based on compositions of sigmoid functions to ensure smooth, bounded behavior across $\lambda$ for any values of the control points. These control point values are the parameters $\thetassp$ that define a parameterized discrepancy model for the SSP SED associated with each individual Diffsky galaxy; systematic errors associated with our fixed collection of SSP SEDs are absorbed by the parameters $\thetassp;$ the parameters $\thetassp$ are allowed to vary from galaxy to galaxy according to the population-level model for the SSP errors.

To create our population-level SSP model, we use the parameters $\psissp$ to describe the probabilistic mapping between $\thetassp$ and galaxy/halo properties. For each parameter $\thetasspi,$ we assume a smooth scaling relation with mass and redshift, $\langle\thetasspi\vert M_{\star}, z\rangle,$ which we parameterize using a composition of sigmoid functions; we further assume independent Gaussian scatter in $\Delta_{\rm SSP}$ centered at each control point in wavelength.

Figure~\ref{fig:ssp_err} gives a visual representation of how our SSP model varies across the galaxy population. Each curve shows a smooth function $\Delta_{\rm SSP}(\lambda)$ that defines a modification to the SSP SED, as in Eq.~\ref{eq:ssp_err_singlegal}. In this figure, we show a randomly selected set of parameters $\psissp$ to illustrate the flexibility of the model. Curves of different color show SSP modifications in galaxies of different stellar mass, as indicated in the legend; Fig.~\ref{fig:ssp_err} illustrates the behavior of this example model at $z=0,$ but the parameters $\psissp$ also capture smooth, possibly non-monotonic dependence on redshift.

The parameters $\psissp$ capture how the SSP SED modifications $\thetassp$ may vary across the galaxy population. Diffsky source code includes numerous versions of the SSP error model described above, with dimension typically ranging from $20-60$.
If SSP characteristics such as the IMF varied with stellar mass and/or redshift \citep[see, e.g.,][]{Bastian_etal2010,offner_etal2014_imf_review,smith_2020_imf_massive_early,van_dokkum_conroy_2024_imf_massive_gals}, then our choice of a fixed IMF would naturally require $M_{\star}$- and redshift-dependent corrections. Thus the parameters $\psissp$ that capture the scaling relations $\langle\thetasspi\vert M_{\star}, z\rangle$ give the model freedom to empirically correct systematic mis-modeling of the SSP SEDs. Our parameterization $\psissp$ specifies a probability distribution, $P(\thetassp\vert M_{\star},z),$ to capture variance in the SSP modifications at fixed stellar mass and redshift. We discuss ongoing and future work on the SSP model in Section~\ref{section:discussion}.

\subsection{Summary}
Diffsky combines parameterized prescriptions for smooth in-situ star formation, bursty star formation, dust attenuation, and galaxy merging to predict galaxy spectra and photometry. Table~\ref{table:notation} gives a compact summary of the notation and nomenclature of the component models outlined in this section.
The formulation of the model naturally produces multi-$\lambda$ predictions of galaxy properties across redshift.
By leveraging the computational performance of JAX, we can conduct expansive gradient-based likelihood analyses, and generate synthetic galaxy catalogs with extreme-scale cosmological N-body simulations; we outline these applications of the Diffsky model in the remaining sections of this paper.

%%%%%%%%%%%%%%%%%%%%%%%%%%%%%%%%%%%%%%%%%%%%%%%%%%
\section{Generative Formulation of Diffsky}
\label{section:generators}

In this section, we describe the generative formulation of Diffsky, in which a cosmological lightcone of dark matter halos with properties $\thetahalo$ is generated as a function of cosmological parameters, $\thetacosmo,$ and then the Diffsky model of $\pdfgalhalo$ populates the halo lightcone with galaxies.

We use the Diffhalos library \citep{Zacharegkas2026} to generate a cosmological lightcone volume of dark matter halos and subhalos with the properties needed by Diffsky, $\thetahalo.$ For halo properties $\thetahalo,$ we use the Diffmah parameters, $\thetamah$, to capture $\Mhalo(t),$ the dark matter halo mass assembly history (MAH). Diffhalos includes models for the $\thetacosmo$-dependence of the halo mass function, ${\rm d}\Mhalo/{\rm d}z,$ and a normalizing flow for the distribution $P(\thetamah\vert z,\Mhalo(z));$ the library implements Monte Carlo generators that supply cosmologically representative samples of the (sub)halo mass function within a lightcone volume, with MAHs of the (sub)halos defined by properties $\thetamah.$
We outline the Diffhalos model below, and refer to Appendix~\ref{appendix:diffhalos} and \citet{Zacharegkas2026} for additional technical details.

The Diffhalos library generates a lightcone of halos, subhalos, and their mass assembly histories by factoring the problem into three separate stages. First, a host halo population is sampled from a cosmology-dependent halo mass function. Second, each host halo is populated with subhalos drawn from a conditional subhalo mass function. Finally, each (sub)halo is assigned a MAH sampled from the PDF $P(\thetamah\vert \Mhalo,\zobs),$ for which we use a normalizing flow trained on high-resolution N-body simulations.

By design, Diffhalos creates a halo population with all the properties needed by the Diffsky model, allowing us to directly transform the halo lightcone into a synthetic sky of galaxy SEDs. The decomposition of the problem enables flexibility for downstream applications. For example, when optimizing Diffsky parameters with gradient descent, using Diffhalos-generated lightcones enables including constraints from faint galaxies without the need for a high-resolution N-body simulation. Rather than generating a halo population from scratch, Diffhalos can extend the resolution limits of the halo mass function in an N-body simulation, or augment a simulated population of host halos with subhalos (see \S\ref{section:mocks} for further discussion of mocks).

Future work on Diffhalos will build upon this extensible framework to improve the realism and complexity of the generated halo population. For example, $\thetacosmo$-dependence can be incorporated into the MAHs \citep{van_den_bosch2002} by leveraging recent advances in cosmological suites of simulations with substructure merger trees \citep[e.g.,][]{bera_diemer_2026,wang_etal26_hod_sham_vs_umachine}. A limitation of the current Diffsky-Diffhalos framework is the lack of a density field in the generated lightcone; correlated halo and density fields could be generated by incorporating Diffhalos into differentiable simulators \citep[e.g.,][]{Li_etal22_pmwd,list_hahn_etal26_discodj_pm_nbody,horowitz_etal25_diffhydro}, or by coupling Diffhalos with other techniques for generating the density field \citep[e.g.,][]{mustafa_etal19_cosmogan,kodi_ramanah_etal20,buisman_etal25_discodj_hmf}. A model connecting the PDF of $\thetahalo$ to the density field, $P(\thetahalo\vert\vec{\delta})$, would enable leveraging the ADDGALS technique \citep{wechsler_etal22_addgals} to produce Diffsky galaxy samples populating computationally efficient low-resolution N-body simulations.
See \citet{Zacharegkas2026} for further discussion of ongoing and future work on Diffhalos.

%%%%%%%%%%%%%%%%%%%%%%%%%%%%%%%%%%%%%%%%%%%%%%%%%%
\section{Mock Galaxy Catalog Production}
\label{section:mocks}

One of the main aims of the Diffsky program is to generate realistic mock galaxy catalogs that can serve for a wide range of science goals related to galaxy formation and cosmology. In this section, we outline how we create synthetic galaxy data by populating cosmological N-body simulations with Diffsky galaxies. As we discuss below, Diffsky mock catalog production is divided into two separate phases: a pre-processing phase involving a set of one-time calculations and cross-matching exercises, and a data-parallel mock production phase. 

As described in the previous sections, Diffsky is a model for the galaxy--halo PDF,  $\pdfgalhalo,$ and so in order to map galaxies onto a simulated population of halos, we require a collection of properties $\thetahalo$ for each simulated halo. We use the Diffmah parameters, $\thetamah$, to capture the mass assembly history (MAH) of the main progenitor branch of each merger tree, and so as part of the simulation pre-processing phase, we fit the MAH of each individual (sub)halo with the five-parameter Diffmah fitting function.

The Diffmah parameters are fit to the full MAH of each halo, between $z=0$ and the redshift the halo is first identified. However, when populating a simulated lightcone, the data are typically arranged into thin shells of redshift, $\zobs,$ occupying small patches of sky. Thus after fitting each simulated MAH with $\thetamah,$ a one-time cross-matching exercise is carried out to attach $\thetamah$ to each halo on the lightcone. 

In addition to the MAH of the main progenitor branch, subhalos also include a paramaterization of the infall history into their host. In particular, Diffsky models of in-situ star formation history and merging both depend {\em jointly} upon properties of the subhalo that directly hosts the galaxy, and of the host halo that contains the subhalo at $\zobs.$ Thus the information we attach to each subhalo on the lightcone includes the array index of the parent halo hosting each subhalo. As described in detail in Appendix~\ref{appendix:merging}, the Diffmerge model accounts for satellite pre-processing  effects \citep[e.g.,][]{wetzel_etal15_preprocessing} by incorporating two separate rounds of possible merging: if a satellite galaxy resides within a sub-subhalo, the satellite can first merge with the galaxy of its lower-mass parent halo (the {\em penultimate host}) before merging with the central of the {\em ultimate host}, i.e., the halo that contains the penultimate host. The calculation of these indices in pre-processing makes it straightforward to include additional characteristics of the host halo associated with each satellite, such as the infall time, and the mass of the host halo and subhalo at the time of infall, for both penultimate and ultimate hosts.

The SED of a Diffsky galaxy is fully described by a handful of parameters $\thetagal,$ and Diffsky mocks ship with columns for $\thetagal$ for every row of the tabular data; this enables users of Diffsky mocks to recalculate the exact, high-resolution SED of every galaxy in the mock, and also to calculate photometry through any bandpass, including bands not shipped with the mock. Calculating the SEDs and photometry of galaxies in Diffsky mocks requires that some care be taken with regard to the treatment of merged satellites. As described in the appendices, the Diffmerge model maps the quantity $\pmerge(\tobs)$ onto each satellite. In applications of gradient descent, $\pmerge$ is continuously valued, but a stochastic Monte Carlo realization is used to make mocks, so in Diffsky mocks the quantity $\pmerge$ can only take on discrete values, $0$ and $1.$\footnote{In detail, to avoid NaNs a fill value of $0.9999$ is used rather than $1.0$.} Publicly available Diffsky mock galaxy catalogs are shipped to include satellites with $\pmerge=1$, even though such objects no longer exist at time $\tobs;$ this enables users of Diffsky mocks to recalculate the SEDs of central galaxies, including the ex-situ contribution from merged satellites; once analyses have computed the SEDs or additional photometry they require, satellites with $\pmerge=1$ should be discarded from all downstream calculations on the lightcone.

The finite mass resolution of an N-body simulation introduces a low-mass limit, $M_{\rm res},$ to the halos available to be populated with synthetic galaxies. For many applications, these resolution limits can be extended by first injecting synthetic halos and subhalos into the lightcone. We accomplish this using the Diffhalos library described in \S\ref{section:generators}. The three-stage formulation of Diffhalos simplifies this technique. First, we can use Diffhalos to augment existing, resolved host halos with new subhalos with masses down to some lower mass limit, $M_{\rm min}<M_{\rm res};$ this is achieved by drawing from the conditional subhalo mass function in the mass range $(M_{\rm min}, M_{\rm res}),$ and then painting Diffmah parameters $\thetamah$ onto the lower-mass synthetic subhalos. Second, a new population of synthetic host halos spanning the mass range $(M_{\rm min}, M_{\rm res})$ is added to the lightcone, along with synthetic subhalos populating these low-mass hosts. As discussed in \citet{Zacharegkas2026}, Diffhalos does not currently have capability to generate synthetic spatial positions that are correlated with the cosmic density field, and so synthetic host halos are distributed randomly on the sky, while synthetic subhalos are distributed according to an NFW profile \citep{nfw_1997}.\footnote{A minor adaptation of this same technique can also be used to create Diffsky mocks based on a simulated population of only host halos, since the simulated host halo population can be augmented with synthetic subhalos, and $\thetamah$ can be painted onto both hosts and subs with Diffhalos.}

Once the quantities $\thetahalo$ are calculated and cross-matched against halos in the lightcone, the generation of Diffsky mock catalogs can proceed in a massively data-parallel job: individual lightcone patches can be populated entirely independently from one another, since each (sub)halo contains a complete set of information needed to draw a realization from $\pdfgalhalo.$ For a mock catalog with galaxies populating halos with $\Mhalo\geq10^{11}M_{\odot}$ across $1000\ {\rm deg}^2$ spanning $0<z<4,$ a typical runtime to produce the dataset is 100 CPU-node hours.

%%%%%%%%%%%%%%%%%%%%%%%%%%%%%%%%%%%%%%%%%%%%%%%%%%
\newpage
\section{Optimizing Diffsky Parameters}
\label{section:fitting_methods}
In the previous sections, we described the mathematical formulation of Diffsky and explained how the model can be used to generate samples of synthetic galaxies. Regardless of whether the dark matter halos underlying the generated samples come from an N-body simulation or a synthetic lightcone, a specific choice of population-level parameters $\psigal$ defines the galaxy--halo PDF, $\psipdfgalhalo,$ and a Monte Carlo realization of this PDF can be used to paint galaxies with properties $\thetagal$ onto the halos with properties $\thetahalo.$ In this section, we give a high-level overview of our methodology for fitting the population-level parameters $\psigal$ to some target observational data.

Diffsky makes differentiable predictions for a full population of galaxies and their SEDs, which opens up a wide range of options for optimization and inference. Here we describe our methods for optimizing $\psigal$ based on a Gaussian likelihood constructed from N-dimensional number densities of galaxy photometry; we provide a fuller technical discussion in Appendix~\ref{appendix:opt_details}; we discuss alternative approaches to optimization and inference in \S\ref{section:discussion}.

Consider an observed galaxy sample spanning some redshift range $z_{\rm min}<z<z_{\rm max},$ with each individual galaxy having a measurement, $\vec{m},$ of its photometry in $N_{\rm phot}$ bandpasses; thus for each galaxy, $\vec{m}\in\mathbb{R}^{N_{\rm phot}}$ is a point in the space of apparent magnitudes. It is straightforward to measure the number density of galaxies occupying a cell in an N-dimensional bin of photometry: one simply counts the number of galaxies with $\vec{m}$ that fall within the N-dimensional bin edges, and divides by the volume of the sample; we denote the measured number density of galaxies in photometry bin $j$ as $y^{j}_{\rm obs}.$ For any particular choice of population-level parameters, $\psigal,$ Diffsky can predict the N-dimensional number density, $y^{j}_\mathrm{pred},$ by either populating the halos in a cosmological N-body simulation or in a synthetic lightcone.

We define a Gaussian likelihood on a collection of $N_{\rm bins}$ of such number densities as follows:
\beq
\label{eq:gaussian_like}
    \mathcal{L}(\psigal) = \sum^{N_{\rm bins}}_{j,k}\Delta y^{j}\mathbf{C}^{-1}_{jk}\Delta y^{k}\\
    \Delta y^{j} = y^{j}_{\rm pred}(\psigal) - y^{j}_{\rm obs}\nonumber
\eeq
where $\mathbf{C}$ is the covariance matrix. We have explored a range of choices for $\mathbf{C}$, such as a diagonal with Poisson errors, jackknife-based covariances, as well as more empirical likelihood functions such as an empirically-weighted mean square error. These differences are immaterial for our present purposes of giving a high-level overview of our methodology; we will return to the specific form of Eq.~\ref{eq:gaussian_like} when we consider an example analysis in \S\ref{section:results}.

To identify a best-fitting point in parameter space, we minimize the function $\mathcal{L}(\psigal)$ via gradient descent to $\partial\mathcal{L}/\partial\psigal$ (see below for further discussion of the gradient computation). We typically use the Adam algorithm to set the learning rate in the gradient descent \citep{kingma_ba_adam_2015}, although we have also explored optimizations based on BFGS \citep{broyden_1970_B_in_BFGS,fletcher_1970_F_in_BFGS,goldfarb_1970_G_in_BFGS,shanno_1970_S_in_BFGS}, and alternatively based on custom-tuned adaptive learning rates. See Appendix~\ref{appendix:opt_details} for further discussion.

In evaluating $\mathcal{L}(\psigal)$ via Equation~\ref{eq:gaussian_like}, the number density $y^{j}_{\rm pred}(\psigal)$ is predicted by summing each synthetic galaxy's contribution to $N_j,$ the number counts in bin $j.$ In a conventional hard-edged histogram, each galaxy contributes either a 0 or 1 to the counts in each bin. We instead use a soft histogram, in which for each bin $j,$ the $i^{\rm th}$ galaxy in the sample contributes a {\em weight}, $0\leq \wphotij\leq 1,$ calculated by convolving the predicted photometry with a smoothing kernel, $\mathcal{K}_{j}(\vec{m});$ the behavior of the smoothing kernel is such that $\mathcal{K}_{j}(\vec{m})\approx1$ when $\vec{m}$ is in the center of bin $i,$ and $\mathcal{K}_{j}(\vec{m})$ smoothly transitions to zero as $\vec{m}$ moves outside the bin boundaries. Using this kernel-smoothed soft histogram\footnote{See \url{diffsky.readthedocs.io} for a pedagogical tutorial on the use of soft histograms in differentiable programming, as well as the presentation of the same material in \citet{hearin_etal21_shamnet}.}, we predict the number density in each bin as follows:
\begin{gather}
    N_j = \sum^{N_{\rm halos}}_{i}\wphotij \label{eq:pred}\\
    \wphotij = \int {\rm d}\thetagal\, P(\thetagal|\theta_{{\rm halo},i})\, \mathcal{K}_{j}(\vec{m}(\thetagal)) \label{eq:weight},
\end{gather}
where $\vec{m}(\thetagal)$ is the photometry of a galaxy with properties $\thetagal$.
Using a soft histogram with the same smoothing kernel to make the observational measurement ensures an apples-to-apples comparison between $y^{j}_{\rm pred}$ and $y^{j}_{\rm obs}$. We note that we define our target summary statistics in terms of {\em apparent} magnitudes rather than other derived quantities such as absolute rest-frame magnitude or stellar mass; this choice avoids baking assumptions about stellar population synthesis directly into the measurement.

Selecting the bins for the case of one-dimensional number densities (such as apparent magnitude distributions) is reasonably straightforward: one typically uses a linearly spaced array with lower and upper bounds set by the typical range of the sample. Defining bin edges in higher dimensions $\vec{m}\in\mathbb{R}^{N_{\rm phot}}$ requires some care; for example, it can be important to avoid selecting an excessive fraction of empty bins; we discuss various considerations related to the selection of N-dimensional photometry bins in Appendix~\ref{appendix:opt_details}.

Optimizing the Diffsky parameters $\psigal$ in terms of a likelihood function based on N-dimensional number densities affords numerous computational benefits. First, we can see from Equations~\ref{eq:gaussian_like}-\ref{eq:weight} that the likelihood evaluation is calculable simply as a weighted sum of the galaxy--halo PDF of each individual galaxy; thus, a differentiable implementation of the individual galaxy--halo PDF guarantees a differentiable likelihood at the population level. Moreover, evaluating each individual PDF requires identical computational work for each galaxy/halo; this feature makes it straightforward to vectorize the likelihood evaluation with {\tt jax.vmap}, and thereby receive large performance boosts, particularly on GPU systems.

\begin{figure*}
\centering
\includegraphics[width=\textwidth]{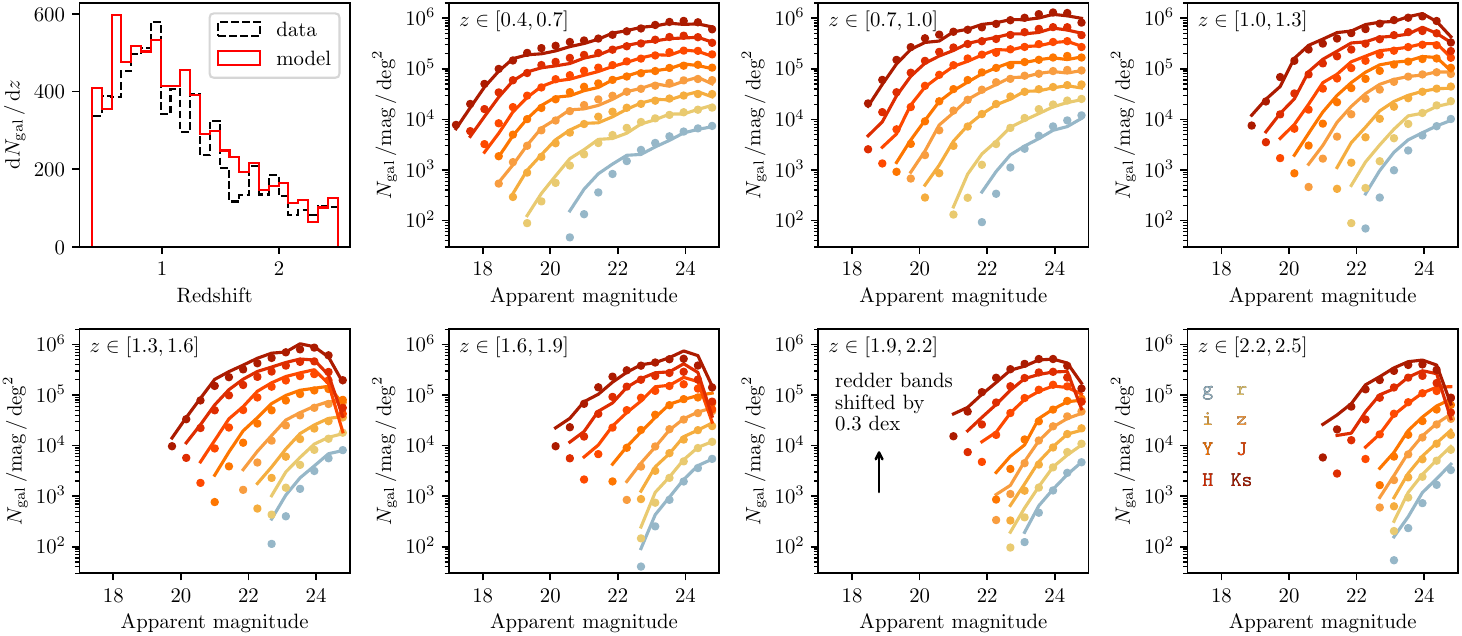}
\caption{{\bf Diffsky fits to COSMOS luminosity functions.} Dashed line (in top left panel) and points (in other panels) represent COSMOS data and solid lines represent Diffsky predictions. The top left panel shows the full redshift distribution of galaxies. Each of the other panels shows a different redshift slice, as indicated in top-left corner of each panel. Each color represents a different photometric band, as indicated in bottom-right panel; curves pertaining to different photometric bands are offset by 0.3 dex to minimize visual crowding. All plots correspond to a selection of i-band apparent magnitude $<25.5$ and g- and r-band magnitudes $<26$, applied to both the model and the data.}
\label{fig:lum_func_fits}
\end{figure*}

From Equations~\ref{eq:gaussian_like}-\ref{eq:weight}, we can also readily see that our likelihood evaluation is natural to parallelize across large halo populations. When calculating the sum in Eq.~\ref{eq:pred} in parallel with $N_{\rm ranks}$ independent processors, each processor sums up halo weights $\wphotij$ for only a subset of $N_{\rm halos}/N_{\rm ranks},$ which can then be aggregated with MPI to compute $N_j.$ This parallelizability applies not only to the evaluation of the likelihood $\mathcal{L},$ but also to the {\em gradients} of the likelihood, $\partial\mathcal{L}/\partial\psigal:$ since differentiation is a linear operator, the gradient of the likelihood can be computed in terms of gradients of the per-object weights, $\partial\wphotij/\partial\psigal.$ For the very large halo populations that are characteristic of cosmological volumes, naive attempts to differentiate $\mathcal{L}(\psigal)$ by simply applying {\tt jax.grad} to the left-hand side of Eq.~\ref{eq:pred} will typically overflow memory; however, parallel evaluation of the per-object gradients facilitates leveraging supercomputing systems for massively parallel gradient descent calculations. We discuss further details and computational aspects of our likelihood analysis in Appendix~\ref{appendix:opt_details}.

Using the Diffhalos library to run optimizations based on synthetic lightcones can be vastly more efficient than using a halo population from an N-body simulation. Diffhalos includes a Quasi Monte Carlo implementation in which the generated halos uniformly span the necessary range of mass and redshift, and each halo comes with an abundance weight, $w_{\rm halo},$ calculated according to the halo mass function. Using abundance-weighted halos dramatically reduces the number of halos needed for convergence, and correspondingly shrinks the memory footprint of the calculation. When optimizing Diffsky parameters using weighted lightcones produced by Diffhalos, the typical runtime is 1-2 CPU-hours.

In the next section, we demonstrate an example calibration of Diffsky by optimizing the parameters $\psigal$ according to N-dimensional histograms of the broadband photometry of galaxies in the COSMOS-20 dataset.

%%%%%%%%%%%%%%%%%%%%%%%%%%%%%%%%%%%%%%%%%%%%%%%%%%
\section{Example Fits to Data}
\label{section:results}
To demonstrate the quality of fits achievable with Diffsky, this section presents results from fitting the model to observational data from the Cosmic Evolution Survey \citep[COSMOS,][]{scoville_etal07_cosmos}, a 2 square degree equatorial field of over 2 million galaxies with spectroscopy and X-ray to radio imaging by most of the major space-based telescopes and several large ground-based telescopes. In particular, we use the COSMOS-20 dataset \citep{Weaver2022}, a photometric redshift catalog of galaxies in the COSMOS field.
Our target data consists of galaxies in this dataset with photometric redshifts between $0.4 < z < 2.5$.
We utilize photometric measurements from the Hyper Suprime-Cam (HSC) g-, r-, i-, and z-band filters \citep{Miyazaki2018,Aihara2019}, as well as UltraVISTA measurements in the Y-, J-, H-, and Ks-band filters \citep{McCracken2012, Moneti2023}.
Specifically, we have tuned the parameters of the Diffsky model to reproduce luminosity functions in each of these bands in different redshift slices.

In Figure~\ref{fig:lum_func_fits} we show the results of these fits, with dashed line in top-left panel and points in other panels representing COSMOS data and solid lines representing the Diffsky predictions.
For all of these fits we set the faintest apparent i-band magnitude to 25.5, and that of r- and g- bands to 26. The top-left panel shows the full redshift distribution of the data and the model.
Each of the other panels shows the apparent magnitude distribution in a specific redshift slice, as indicated by the in-panel annotation. Each color represents a different photometric band, which are offset by 0.3 dex for visual clarity.
Based on these results, we see that Diffsky produces a synthetic galaxy population whose apparent magnitude functions are in good agreement with COSMOS-20 over a wide range of brightness, wavelength, and redshift.

The primary aim of this section is merely to demonstrate the effectiveness of our optimization methodology with an example analysis. We leave for future work the derivation of a fine-tuned calibration according to a more expansive compilation of multi-survey data.

%%%%%%%%%%%%%%%%%%%%%%%%%%%%%%%%%%%%%%%%%%%%%%%%%%
\section{Gradient-based Uncertainty Quantification}
\label{section:hmc}
\begin{figure*}
\centering
\includegraphics[width=8cm]{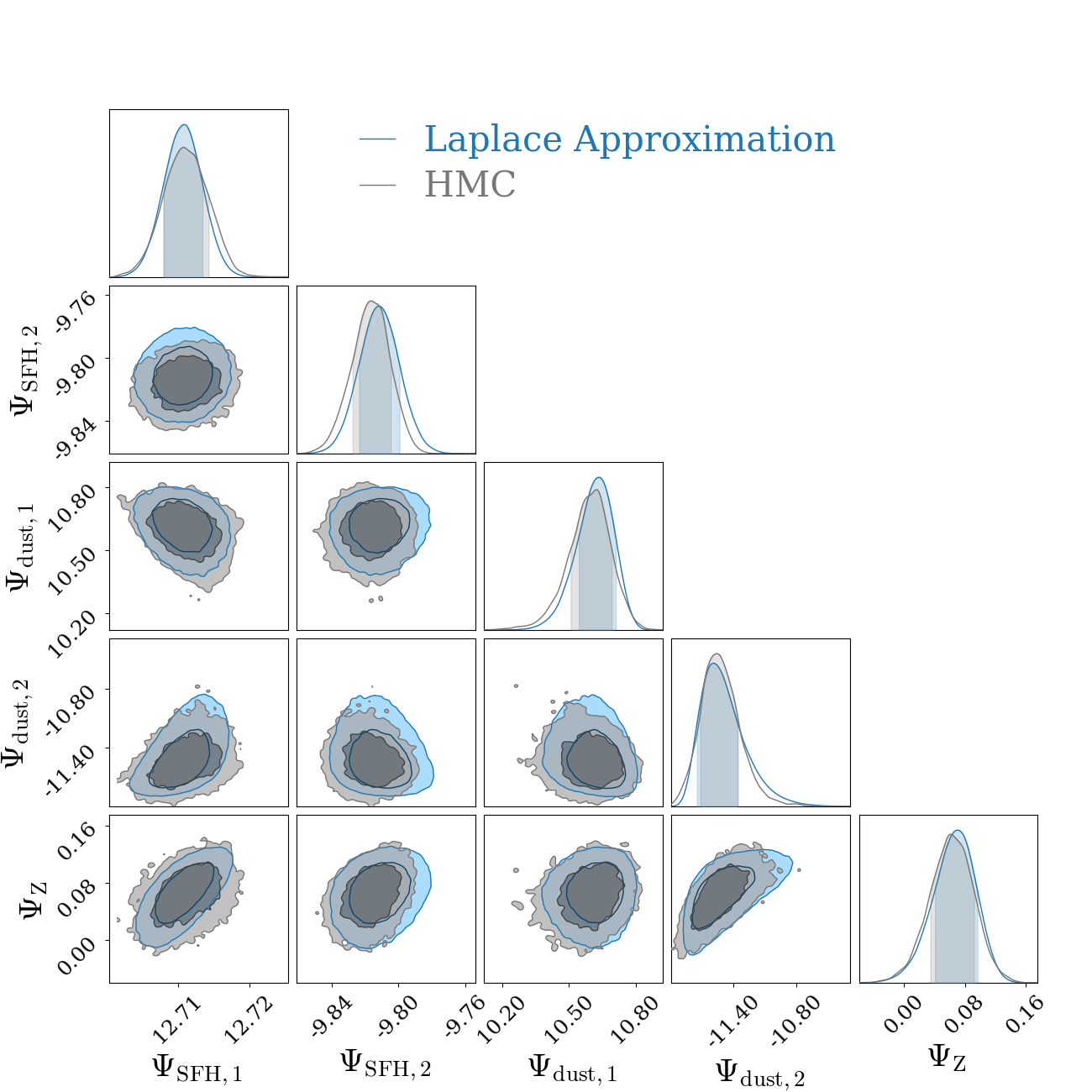}
\includegraphics[width=8cm]{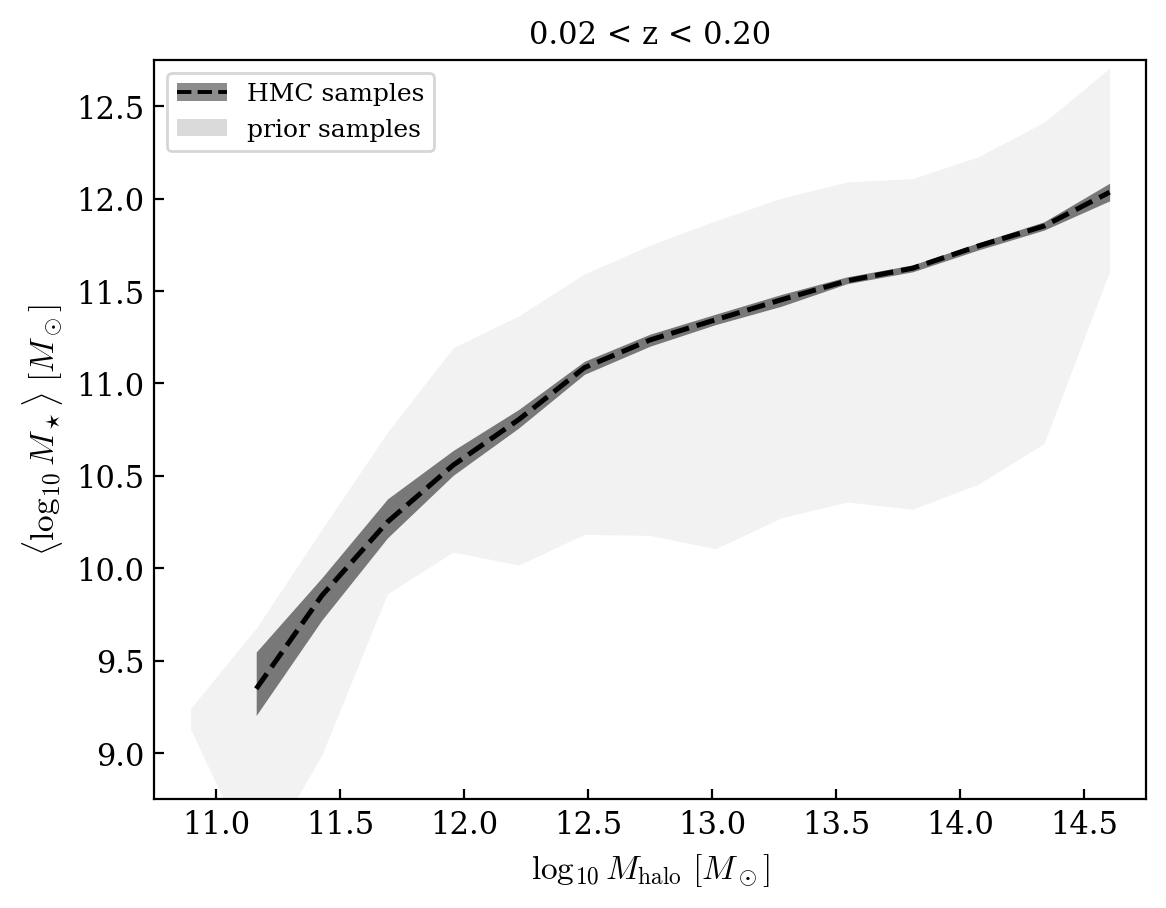}
\caption{{\bf Sampling Diffsky parameters with HMC}. The left-hand panel shows a corner plot of a subsample of Diffsky parameters varied in an HMC chain based on target photometry of SDSS galaxies. The gray density maps show the probability density with the $1\sigma,$ and $2\sigma$ contours. For the 5 parameters in the corner plot, we show two SFH parameters $\Psi_{\rm SFH,1}$ and $\Psi_{\rm SFH,2},$ two dust parameters $\Psi_{\rm dust,1}$ and $\Psi_{\rm dust,2},$ and one metallicity parameter, $\Psi_{\rm Z}$. The blue regions in the corner plot show posteriors derived from the Laplace approximation. The right-hand panel shows the Posterior Predictive Distribution (PPD) of the stellar-to-halo-mass relation; the shaded regions shows the variance in the PPD estimated from 200 draws from the posteriors (dark gray) and the priors (light gray).}
\label{fig:hmc_example}
\end{figure*}

Building on the optimization methods in \S\ref{section:fitting_methods} and their application to COSMOS-20 data in \S\ref{section:results}, we now turn to full posterior inference using Hamiltonian Monte Carlo \citep[HMC,][]{duan_etal87_hmc,neal_2011_hmc_chapter} to draw samples of $\psigal$ from the posterior probability distribution, $P(\psigal\vert y)$. While standard MCMC struggles in high dimensions, HMC leverages the availability of likelihood gradients to improve sampling efficiency when $N_{\rm dim}\gtrsim20$. This efficiency is essential for exploring Diffsky’s parameter space, which typically spans $N_{\rm dim}\approx100\text{--}200$ parameters depending on the particular model formulation.

As a demonstration, we utilize target photometry from the Sloan Digital Sky Survey \citep[SDSS,][]{York2000}. Specifically, we use galaxies in the Main galaxy sample \citep{strauss_etal02_sdss_main} with $r$-band apparent magnitudes of $r<17.5$. Using the methods outlined in \S\ref{section:fitting_methods} and detailed in Appendix~\ref{appendix:opt_details}, we construct a likelihood function based on galaxy number densities measured in five 1-dimensional histograms of the SDSS {\it g, r, i} apparent magnitudes and the $g-r$ and $r-i$ colors. Because the goal of this exercise is merely to demonstrate the ability of our forward modeling methodology to derive Diffsky posterior samples, for this example application we set up a toy problem with a diagonal covariance matrix of a Gaussian likelihood. %defined by Poisson errors in each photometry bin. 
Furthermore, in our toy problem we only use SDSS number densities to define our initial target data vector, $y_{\rm SDSS}$. We optimize the Diffsky parameters according to $y_{\rm SDSS}$ to determine the best-fitting model, $\Psi_{\rm fid}$. We then generate a synthetic lightcone with Diffhalos which spans the same redshift range as the data, $0.02<z<0.2,$ and apply $\Psi_{\rm fid}$ to this synthetic lightcone to predict $y_{\rm fid},$ a {\em fiducial} target data vector that we use thereafter in the HMC exercise. Although we generally find comparably good-quality fits to SDSS as we found for COSMOS-20 in \S\ref{section:results}, using self-generated data eliminates any complications from model misspecification in our toy problem.

The corner plot in the left-hand panel of Figure~\ref{fig:hmc_example} shows our results of drawing posterior samples using the No-U-Turn Sampler \citep[NUTS,][]{hoffman_gelman_2014_nuts} implementation in {\tt Blackjax} \citep{Cabezas_etal24_blackjax}. Each chain is run for $N_{\rm steps}=2500$ after an initial burn-in phase, using the $\hat{R}<1.01$ statistic to asses convergence \citep{gelman_rubin_92}. The gray density maps in Fig~\ref{fig:hmc_example} show the probability density of the HMC samples, and the black curves show the $1\sigma$ and $2\sigma$ contours. We show a subset of just 5 parameters in the corner plot: two SFH parameters $\Psi_{\rm SFH,1}$ and $\Psi_{\rm SFH,2}$ that control the $\Mhalo$-dependence of star formation efficiency, two dust parameters $\Psi_{\rm dust,1}$ and $\Psi_{\rm dust,2}$ that control the sSFR-dependence of dust attenuation, and $\Psi_{\rm Z}$ which sets the normalization of the mass--metallicity--redshift scaling relation.

We derive these posteriors in the {\em unbounded parameter space}, $\tilde{\Psi}_{\rm gal},$ which is related to the physical parameter space $\Psi_{\rm gal}$ through a smooth bijection, $\tilde{\Psi}_{\rm gal}\equiv\mathcal{U}({\Psi}_{\rm gal}),$ which is accompanied by the inverse transformation ${\Psi}_{\rm gal}\equiv\mathcal{U}^{-1}(\tilde{\Psi}_{\rm gal}).$ Points in the unbounded parameter space $\tilde{\Psi}_{\rm gal}$ can take on any value in $\mathbb{R}^{n};$ the bijective function $\mathcal{U}$ ensures that the corresponding point ${\Psi}_{\rm gal}$ respects reasonable physical and mathematical bounds. In both our gradient descents and posterior sampling, gradients are always computed in the unbounded space to ensure that each step along the gradient remains in the physically bounded space. Bijective parameter transformations are part of the core functionality of modern probabilistic programming language libraries such as Stan \citep{stan_ppl} and Pytorch \citep{Paszke19_pytorch}; the Diffsky library includes custom versions of these bijections, tailored to the physical constraints of each component model \citep[see Appendix A of][for further technical details]{hearin_etal21_diffmah}.

The blue contours in Figure~\ref{fig:hmc_example} show posterior samples derived with the {\em Laplace approximation} instead of HMC. In the Laplace approximation, the posterior is estimated with a multivariate Gaussian centered at $\Psi_{\rm fid},$ with covariance defined by $H(\Psi)\equiv-\nabla^2\log P(\Psi\vert y),$ the negative Hessian of the log posterior. In our HMC chains, we use this Hessian to define the inverse mass matrix used by the sampler. Although the Laplace approximation is only a local approximation to HMC-derived posteriors, it is a highly efficient alternative that may be sufficiently accurate for some downstream applications of Diffsky. For example, in future work we aim to use Diffsky to produce a {\em suite} of mock galaxy catalogs for the DESI and LSST DESC collaborations, such that each catalog in the suite is statistically consistent with some observational data within some target tolerance (see \S\ref{subsec:discuss_mocks} for more details). For such an application, high-accuracy confidence intervals on physical parameters are not strictly needed; instead, it suffices to have a collection of mocks that span the range of systematic uncertainty in galaxy formation physics. The similarity of the blue ellipses and gray contours in Figure~\ref{fig:hmc_example} shows that posteriors with the Laplace approximation are a promising, computationally-efficient alternative to HMC for such an application. When carrying out Bayesian inference on $\sim30$ Diffsky parameters using weighted lightcones produced by Diffhalos, the typical runtime for HMC is 2-3 CPU-hours, compared to 1-2 CPU-minutes for the Laplace approximation.

In the right-hand panel of Figure~\ref{fig:hmc_example}, we show the {\em Posterior Predictive Distribution} (PPD) of the stellar-to-halo-mass relation (SHMR) derived from the HMC chains in the left-hand panel. The vertical axis shows the average stellar mass at $z=0$ plotted as a function of halo mass on the horizontal; the dashed black curve shows the SHMR of the fiducial model $\Psi_{\rm fid};$ the dark gray band shows the variance in the SHMR calculated from 200 random samples of the posteriors; the light gray band shows the SHMR variance calculated from 200 samples drawn from the priors on our parameters. Diffsky has a high-dimensional parameter space that is challenging to visualize through a standard corner plot; PPDs provide an intuitive tool for visualizing how the variance in the chains manifests in familiar observables, such as the SHMR. In future work, we can also use PPDs to examine the variance in observables (e.g., clustering measurements) which were deliberately withheld from the likelihood in order to perform rigorous out-of-sample validation tests.

The primary aim of this section is to demonstrate the propagation of Diffsky gradients in a Bayesian uncertainty analysis with HMC and the Laplace approximation. In future work using a multi-survey likelihood function, we will be using this machinery to quantify parameter degeneracies, to derive confidence intervals on best-fitting parameters, and to create a suite of Diffsky mocks that span the range of systematic uncertainty in galaxy formation physics (see \S\ref{section:discussion} for further discussion of future work).

%%%%%%%%%%%%%%%%%%%%%%%%%%%%%%%%%%%%%%%%%%%%%%%%%%

\section{Discussion}
\label{section:discussion}
As discussed in \S\ref{section:intro}, theoretical models connecting dark matter halos to galaxies are traditionally categorized into two broad classes: empirical models such as the HOD, CLF, and SHAM, and semi-analytic models (SAMs). The formulation of Diffsky does not fit neatly into this taxonomy. In \S\ref{subsec:discuss_sams}, we outline some of the common elements and key distinctions between Diffsky and SAMs; in \S\ref{subsec:discuss_hodsham}, we compare the formulation of Diffsky to halo occupation models; and in \S\ref{subsec:sham_comparisons}, we compare Diffsky to subhalo-based empirical models. We discuss ongoing model developments (such as incorporating more physics into the model and including additional observational constraints) in \S\ref{subsec:model_work}. Finally, in \S\ref{subsec:discuss_mocks} we discuss some existing mock galaxy catalogs which were created with preliminary versions of Diffsky, as well as plans for future mock catalogs.

\subsection{Comparison to semi-analytic models}
\label{subsec:discuss_sams}

The Diffsky model is similar to a traditional SAM in that both models make predictions for a cosmological population of galaxy SEDs using stellar population synthesis (SPS, as in Eq.~\ref{eq:seddef}); SPS-based predictions provide a natural framework for joint, multi-wavelength analyses of multiple galaxy samples at once, including their cross-correlations. Diffsky and SAMs are also formulated to use the same simulated data product as input: substructure merger trees in a cosmological N-body simulation. In detail, Diffsky uses a smooth fitting function to approximate this merger tree (see Appendix~\S\ref{appendix:diffhalos}) whereas SAMs use the full merger tree, but both models rely on the merger tree to enable predictions for the {\em redshift evolution} of galaxy populations. As discussed in \S\ref{subsec:discuss_hodsham}, this is the salient feature that enables Diffsky and SAMs to address the challenges faced by empirical models in analyzing multi-redshift data.

While Diffsky and SAMs both rely on substructure merger trees and SPS methods to make predictions for galaxy populations, these predictions are made with different underlying mathematical frameworks. While SAMs make predictions for the galaxy distribution by solving a system of coupled ODEs along the merger tree of each dark matter halo, Diffsky instead relies on parameterized families of solutions to these same ODEs. As discussed below, the fully parametric formulation of Diffsky has significant computational benefits, but the cost of this formulation is the need to  validate the flexibility of the assumed functional forms used in the model.

As an example to contrast these two frameworks, consider how SAMs and Diffsky each predict the star formation history (SFH) of a galaxy.
In a SAM, galaxy SFH is predicted by solving a set of ODEs that regulate the transfer of mass, energy, and momentum between different reservoirs in the galaxy, such as hot and cold gas components that coevolve with a stellar component; SFH is thus an {\em emergent property} that arises from the assumed physics in SAMs. By contrast, galaxy SFH in Diffsky is {\em directly parameterized} with Diffstar \citep{Alarcon2023}, a fitting function formulated in terms of dark matter halo assembly, star formation efficiency, and quenching. Below, we discuss the validation challenges created by this modeling choice, but first we highlight some of the computational benefits that motivate using parameterized families of approximate ODE solutions as the basis of our modeling framework.

Our formulation has been designed to reap computational performance benefits from autodiff libraries such as JAX, which are heavily optimized for vectorized tensor calculations. Diffsky predictions for large galaxy populations involve simply batch-evaluating parameterized functional forms, which naturally parallelizes well across thousands of GPU threads, since each independent thread always receives the same work. This efficient GPU parallelism is more challenging to achieve with SAMs, since the differential equations can become stiff for certain regions of galaxy parameter space, requiring adaptive time stepping that leads to very different amounts of computational work for different galaxies \citep[see][for further discussion in the context of a differentiable SAM]{pandya_etal26_sapphire}.

A downside of the Diffsky formulation is that for each ingredient that we directly parameterize, we need to validate that our choice of functional form is able to faithfully capture the physically plausible range of variation in the relevant physics. This is an especially challenging task for the case of galaxy SFH, which is not directly observable, and is commonly only inferred indirectly by fitting SPS models to galaxy SEDs.
By contrast, consider the analogous effort to build a parameterization of the stellar-to-halo-mass relation (SHMR). The modern functional forms for the SHMR \citep[e.g.,][]{moster_etal10,behroozi_etal10} were originally developed using Subhalo Abundance Matching (SHAM) as a guide: by requiring that the SHMR produces a synthetic galaxy population with the correct stellar mass function, the SHAM technique provides a non-parametric mapping from halo mass to stellar mass \citep[for an overview, see Section 2 of][]{hearin_etal21_shamnet}. This non-parametric mapping can essentially be used as an answer key for the correct shape of the functional form used to approximate the SHMR. There is no analog to SHAM that can be used to train a functional form for a population-level model of galaxy SFH. Instead, we rely on simulations of SFH to provide physically plausible realizations of galaxy assembly. In \citet{Diffstarpop2025}, we stress-tested DiffstarPop with three very different SFH simulations: the Galacticus SAM \citep{Benson2012}, the IllustrisTNG hydro simulation \citep{Nelson2018a}, and UniverseMachine \citep{behroozi_etal19}. We found that the functional forms adopted in DiffstarPop are able to accurately approximate each simulated distribution of stellar mass and star formation rate across a wide range of halo mass and redshift; this gives some confidence that DiffstarPop is sufficiently flexible to capture the SFH of galaxy populations in the real Universe. As we continue to develop Diffsky, we are carrying out analogous validation efforts using SAMs and hydrodynamic simulations for each ingredient in the model.

We conclude this section by highlighting a second key difference between Diffsky and SAMs: the formulation of Diffsky is fundamentally probabilistic. In the parameter space of a SAM, once the merger tree of an individual dark matter halo is specified, the predicted galaxy properties are deterministically calculated by solving the assumed ODE system. In Diffsky, the galaxy--halo connection parameters $\psigal$ fully specify $\psipdfgalhalo,$ but our predictions are probabilistic in the sense that two halos with identical assembly histories $\thetahalo$ can host galaxies with different SFHs and SEDs. Thus relative to SAMs, the probabilistic formulation of Diffsky implies additional variance in galaxy properties at fixed halo properties; additional variance in $\theta_{\rm gal}$ at fixed $\theta_{\rm halo}$ is motivated by the litany of physics that is absent from gravity-only N-body simulations, but is operative in hydro simulations \citep[e.g.,][]{sales_etal12}.

\subsection{Comparison to empirical halo occupation models}
\label{subsec:discuss_hodsham}

In empirical models such as the HOD and CLF, the N-body simulated data product underlying the predictions differs from the substructure merger trees used by SAMs and Diffsky. Instead, the HOD and CLF take as input a {\em host halo catalog} -- a simulated population of distinct host dark matter halos. The HOD and CLF are referred to as ``halo occupation models" \citep[as in, e.g.,][]{Wechsler2018} because their predictions are defined by parameterized functions specifying the abundance of central and satellite galaxies within distinct host halos. For the case of the HOD, the root quantity that is typically modeled is the mean occupation function, $\langle N_{\rm gal}\vert\Mhalo\rangle,$ the average number of galaxies of a particular type that live in host halos of mass $\Mhalo.$ The mean occupation function is then decomposed into central and satellite galaxies, whose abundance as a function of host halo mass is separately parameterized:
\beq
\label{eq:hod}
\langle N_{\rm gal}\vert\Mhalo\rangle=\langle N_{\rm cen}\vert\Mhalo\rangle+\langle N_{\rm sat}\vert\Mhalo\rangle.
\eeq
In typical HODs, $\langle N_{\rm cen}\vert\Mhalo\rangle$ is modeled with an error function, and $\langle N_{\rm sat}\vert\Mhalo\rangle$ is modeled with a power law. The free parameters of the HOD vary the shape of these assumed functional forms, enabling HOD models to be fit to galaxy samples selected by a wide range of different cuts.\footnote{The CLF is qualitatively similar to the HOD, but the occupation is $\Phi_{\rm gal}(L\vert\Mhalo),$ the galaxy luminosity function conditioned on halo mass.} The general shape of these functional forms was originally motivated by the shape exhibited in mass-selected galaxy samples in hydrodynamic simulations \citep{Berlind2003}, and also in early catalogs of resolved substructure \citep{kravtsov_etal04}, but extensions of these occupation functions are often applied to galaxies with more complex selection functions, such as those based on cuts in broadband color \citep{zehavi_etal11}, star formation rate \citep{jimenez_contreras_etal19_hod_extensions}, or emission line strength \citep{rocher_etal23_desi_hod_elg}.

The HOD is an especially compact model describing the galaxy--halo connection of a single galaxy sample at a time, but it is difficult to extend the HOD to make joint predictions for multiple galaxy samples at once. The root cause of this difficulty lies in the defining functional form of the HOD, Eq.~\ref{eq:hod}, which has only a tenuous connection to the physics of galaxy formation, and pertains only to a particular galaxy sample with a specific selection function (i.e., a single tracer).
While it is possible to design a multi-tracer HOD framework for the selection functions of galaxies in contemporary surveys \citep[e.g.,][]{xu_etal18_conditional_cmd_hod,Yuan2022a}, this is a complex problem which requires making assumptions about the mutual halo occupation correlations between different tracers, e.g., $\langle N_{\rm cen,1}\cdot N_{\rm sat,2}\rangle$. As a direct result of this formulation of the galaxy--halo connection, HOD models of observationally realistic galaxy samples rely on empirically engineered functional forms with free parameters that have minimal guidance from physics for their expected values and typical range.

Not only does the functional form of the HOD typically pertain to a single tracer at a time, it also applies to a single redshift at a time. Thus, relying on the HOD to make joint predictions for galaxies at different redshifts requires making assumptions about the redshift-dependence of halo occupation, HOD(z). For example, \citet{Zaidi2026} impose a continuity prior on the redshift evolution of HOD parameters. 
However, this redshift-dependence is complex even for a single sample selected by its photometry, because the apparent magnitude of a galaxy is strongly influenced by specific spectral features passing in and out of the photometric bandpass; this leads to numerous ``wiggly" features in the color--redshift relation \citep[see, e.g., Figures 5-6 of][]{OpenUniverse2025}, and empirically modeling these features would again lead to a proliferation of free parameters without physically-grounded priors.

These considerations highlight a fundamental limitation of using halo occupation models to analyze contemporary large-scale structure with multiple tracers and/or multiple redshifts. In the HOD, one actually pays a penalty as more data are included: each new tracer and redshift range requires introducing a new set of free parameters. These limitations of halo occupation models are a reflection of the era in which these models were born: HOD and CLF models originated in the early 2000s, and were designed to analyze single-redshift spectroscopic galaxy samples with a homogeneous selection function \citep[e.g.,][]{Yang2003,yang_etal04,Zheng2005}. However, contemporary cosmology surveys enable joint analyses of multiple galaxy samples across redshift. SPS-based models such as Diffsky are better suited for this type of joint analysis: there is an up-front cost of working with a higher-dimensional parameter space, but the parameters of these models become more tightly constrained as new data are included.

As discussed in \S\ref{subsec:discuss_sams}, the development of Diffsky relies on SAMs and hydrodynamic simulations to provide target data that are critical to our validation program.
Diffsky can analogously provide validation data that may be useful to stress-test the functional forms assumed by the HOD/CLF to capture redshift evolution and multi-tracer cross-correlations. This kind of validation exercise has been explored previously using individual hydro simulations \citep[e.g.,][]{hadzhiyska_etal23_mtng_hod,wang_etal26_assembias} and empirical SFH models \citep{wang_etal26_hod_sham_vs_umachine}; the computational efficiency of Diffsky affords an exhaustive exploration of parameter space that could further improve the robustness of such efforts.

\subsection{Comparison to subhalo-based empirical models}
\label{subsec:sham_comparisons}
As discussed in \S\ref{subsec:discuss_hodsham}, in the HOD the number of satellite galaxies in a host halo is directly parameterized. By contrast, in subhalo-based empirical models such as Subhalo Abundance Matching (SHAM), satellite galaxies are modeled by including subhalos in the core simulated data product used by the model. In SHAM, a single synthetic satellite is mapped onto each simulated subhalo in the substructure catalog, and a single central is mapped to the center of each host halo. The SHAM mapping is constructed between a single (sub)halo property and a single galaxy property such as stellar mass or absolute rest-frame magnitude \citep{tasitsiomi_etal04_sham,vale_ostriker_2006_sham,conroy_etal06}.

In modern implementations, the SHAM mapping is constructed in terms of halo properties that are derived from the main progenitor history of each merger tree. For example, in \citet{reddick_etal13}, it was found that galaxy clustering measurements in SDSS favor SHAM models based on $V_{\rm peak},$ the peak historical value of the halo circular velocity, $V_{\rm max};$ in \citet{chaves_montero_etal16_vrelax}, the quantity $V_{\rm relax}$ derived from the evolution of $V_{\rm max}$ along the merger tree was shown to correlate most strongly with galaxy stellar mass in the EAGLE hydrodynamical simulations \citep{crain15_eagle}.  SHAM thus leverages considerably more information in the simulation relative to typical halo occupation models: SHAM models are based on value-added substructure catalogs that have been augmented with additional columns that essentially summarize information contained in the full merger tree. Diffsky similarly uses substructure catalogs with merger tree information included, but Diffsky takes this augmentation a step further by using $\thetahalo$: the Diffmah parameters that encode the entire mass assembly history (MAH) of the halo.

Whereas in SHAM, stellar mass is directly mapped onto each (sub)halo, in Diffsky the stellar mass of each galaxy is calculated by a cumulative integral of its star formation history (SFH) up until the time of observation. SFH-based predictions for stellar mass in Diffsky thus naturally produce correlations with halo MAH, whereas in SHAM there is no correlation between stellar mass and the chosen primary halo property (unless it is put in by hand with another empirical ingredient). In future work, Diffsky could be used to inform and stress-test the parameterizations of such ``assembly bias" effects adopted by modern SHAM parameterizations \citep[e.g.,][]{lehmann_etal17_sham_assembias,contreras_etal21_assembias_flex}, and such models could in turn inform the priors of the Diffsky SFH parameterization.

In recent years, the SHAM technique has been adapted \citep[][SHAMe]{contreras_etal21_shame} by including parametric freedom for ``orphan" subhalos to derive cosmological constraints based on small-scale clustering and lensing \citep{mahony_etal26_shame_cosmology}.
The SHAMe model has recently been extended to provide a mapping of galaxy star formation rate (SFR) onto halos \citep[SHAMe-SF,][]{ortega_martinez_shame_sf_2024,ortega_martinez_shame_sf_2025}, enabling cosmological constraints with emission line-selected galaxy samples (ELGs) \citep{ortega_martinez_2026_elg_cosmology_desi_1percent}. In future work discussed further in \S\ref{subsec:discuss_mocks}, we aim to use Diffsky to inform and validate such SHAM extensions in a new ``mock challenge" that builds upon previous efforts \citep[e.g.,][]{krause_beyond_2pt_challenge_2025}.

\subsection{Ongoing and future model development}
\label{subsec:model_work}

While the observational fits presented in \S\ref{section:results} highlight the potential of our methodology, Diffsky remains under active development. In this section, we discuss several areas of active ongoing research that we aim to incorporate into Diffsky in future work.

One of the largest sources of systematic uncertainty in Diffsky comes from our choice of SSP library (see discussion in \S\ref{subsec:SSP}), and addressing this systematic is a major area of our current modeling efforts. In one thread of effort, we have developed a prototype model of nebular emission, and fit the parameters of the model to the H$\alpha$ luminosity function measured with the HiZELS survey \citep{sobral_etal13_hizels}; this is the approach used to calibrate Diffsky to produce mock galaxy catalogs for the Nancy Grace Roman Space Telescope \citep[see, e.g.,][for a recent application]{spezzati_etal25}. Additional degrees of freedom in the SSP library beyond age and metallicity are likely to play an important role in making realistic predictions for line--line correlations; for example, in \citet{vandenbussche_etal26_popcosmos_ssp}, results based on the pop-cosmos model \citep{alsing_etal24_popcosmos,thorp_etal24_popcosmos} have been used to identify a five-dimensional space that best captures realistic variability in the SEDs of stellar populations; the effect of $\alpha$-enhancement has been shown to significantly impact predictions for stellar populations \citep[e.g., BPASS,][]{byrne_etal25_bpass_alpha_enhance}. Motivated by these results and by recent progress in modeling emission lines with machine learning \citep[e.g.,][]{khederlarian_etal24,li_leja_etal25_cue}, we are developing both a physics- and an AI-based model of emission lines that we will incorporate into future Diffsky mocks and software releases.

Systematic uncertainty in dust attenuation is among the leading contributions to the error budget in contemporary SED models \citep{hahn_melchior_dust_2025}, and our population-level model of dust attenuation (DiffdustPop, described in \S\ref{subsec:dust}) is also under particularly active development.
We have designed DiffdustPop by building upon earlier work \citep[e.g.,][]{Noll2009,Calzetti2000,Leitherer2002,charlot_fall2000,Lower2020,Lower2022,Lower2023}, and we have confirmed that the model provides us with sufficient flexibility to capture the trends seen in a wide range of observational photometric data; however, we have not yet fully stress-tested DiffdustPop using results from hydrodynamic simulations.
Recently, \citet{Sommovigo_etal26_dustpop_ltu} used synthetic dust attenuation curves from the IllustrisTNG simulations to demonstrate that the diversity of attenuation curves is fully captured by a handful of key features in the shape of attenuation curves, and that the correlations between these features and galaxy properties are regulated primarily by star-formation rate surface density, metallicity, and stellar-dust geometry.
In future work, we intend to stress-test whether DiffdustPop is able to fully capture the effects of dust attenuation seen in hydrodynamic simulations; we will similarly use spectral synthesis codes such as \textsc{hyperion} \citep{robitaille_etal11_hyperion} to create grids of attenuation curves \citep[as in][]{benson_18_cloudy} to stress-test our model, as well as to assess simplifications and dimensionality reduction that retain flexibility and physical realism.

Beyond SED modeling, incorporating baryonic effects into the Diffsky framework is another area of active development.
Baryonic feedback has been shown to impact physical processes like satellite merging \citep[e.g.,][]{nadler_etal18, baggen_etal26}, as well as observables such as galaxy-galaxy lensing \citep{chaves_montero_etal23_lensing_is_low} and kinematic and thermal Sunyaev-Zel'dovich effects \citep[e.g.,][]{liu2026}.
A key component of modeling baryonic effects is the evolution of the radial density profile of dark matter halos; while not yet incorporated into the SED prediction framework presented here, the coevolution of halo mass assembly and internal structure fits naturally into the Diffsky framework \citep{Stevanovich2023}. In our current effort building upon previous work \citep{Pandey2025}, we are building an extension of Diffsky that predicts how gas properties evolve in a halo as a function of mass, concentration, redshift, and baryonic feedback strength. In analogy to our validation effort with DiffstarPop \citep{Diffstarpop2025}, in ongoing work we are stress-testing our chosen functional forms using results from hydrodynamic simulations, as well as comparing our predictions to those of existing baryonification models \citep[e.g.,][]{Keruzore2024,lau_nagai_etal25_bp_uchuu,schneider_etal25_baryonification_update}.

The physics of galaxy formation is complex and multi-faceted, and many aspects of Diffsky are still under active development. Nonetheless, the current state of the model is already able to reproduce galaxy properties for a wide range of samples, surveys, and redshift (see e.g., Figure~\ref{fig:lum_func_fits}), and so as we continue to improve our model, we are using Diffsky to generate observationally realistic mock galaxy catalogs to support the wider cosmology community.
In the following section, we describe some of the existing synthetic galaxy catalogs that have already been generated with Diffsky, and outline future plans for new releases of Diffsky mocks.

\subsection{Existing and future mock galaxy catalogs}
\label{subsec:discuss_mocks}

Synthetic galaxy catalogs have become part of the core infrastructure of current and future cosmology surveys.
For instance, mock catalogs have been created to stress-test systematics and support analyses in the DES \citep[e.g.,][]{Mice2015,Crocce2015,Buzzard2019,Cardinal2023}, HSC \citep[e.g.,][]{takahashi_etal17_hsc_mocks,ishikawa_etal23}, Euclid \citep[e.g.,][]{Flagship2025}, and DESI \citep[e.g.,][]{ishimaya_etal21_uchuu_sims,prada_etal23_uchuu_desi_mocks,Maksimova2021,garrison_etal21_abacus,yuan_etal22_abacushod,yuan_etal23_desi_one_percent_mocks,Hadzhiyska2023}.
A common use-case within the field is to rely on these mock galaxy catalogs to test the robustness of cosmological analyses with respect to modeling choices and systematic errors.
These mock validation tests, or ``mock challenges,'' are particularly critical for harnessing the statistical power of the non-linear regime and higher-order clustering measurements \citep{krause_beyond_2pt_challenge_2025}.

Preliminary versions of the Diffsky model have already been used to generate mock galaxy catalogs for multiple cosmological surveys and mock validation tests.
An early version of Diffsky was first used in the creation of cosmoDC2 \citep{Korytov2019}, a large synthetic galaxy catalog designed to support dark energy science with LSST.
An early prototype was used to generate realistic galaxies in \citet{OpenUniverse2025}, a cross-collaboration effort to produce matched simulated imaging for multiple surveys, including LSST and the Nancy Grace Roman Space Telescope.
A development version of Diffsky was used to create synthetic galaxy catalogs for the DESI Emulator Mock Challenge (Beltz-Mohrmann et al. in prep.), designed to validate the robustness of the galaxy-halo connection models used within the DESI Collaboration \citep[e.g., Paillas et al. in prep.,][]{Lange2025}.
We are presently using Diffsky to create a new set of mock galaxy catalogs based on the Last Journey Simulation \citep{LastJourney}, as well as the Discovery Simulations \citep{beltz_mohrmann_etal25_discovery_sims}.

A limitation of many previous mock challenges is that heavy computational demands have restricted analyses to utilizing a single hydrodynamic simulation or galaxy--halo connection model. Using the techniques described in \S\ref{section:hmc}, Diffsky is well-positioned to improve upon the robustness of such analyses by generating a \textit{suite} of mock datasets, where each member of the suite produces reasonable fits to observational data, and such that the variance captured by the suite spans the range of uncertainty in the galaxy--halo connection. 

In our efforts to produce realistic mock galaxy catalogs, we have thus far focused on fitting Diffsky to observables such as number densities, luminosity functions, and color distributions. In future work, we aim to go beyond constraints from one-point functions, and to fit Diffsky using differentiable summary statistics of large-scale structure such as galaxy clustering and lensing, for example using the gradient-propagation techniques introduced in \citet{hearin_etal21_shamnet}, or with emulators as in \citet{contreras_etal23_shame_emulators}.

Ultimately, we intend to use Diffsky to model the galaxy-halo connection within a cosmological inference pipeline, fitting the model jointly to multiple galaxy samples observed with different surveys, including cross-correlations.
There are numerous methods we will explore for performing cosmological inference with Diffsky, including Cosmological Evidence Modeling \citep{Lange2019}, cosmological rescaling techniques \citep[e.g.,][]{angulo_white_2010, Angulo2021}, and using differentiable simulations \citep[e.g.][]{Li2022, Li2024, Hahn2024}. Simulation-based inference \citep[SBI,][]{cranmer_etal20_sbi_review} is another viable inference framework that has been shown to be quite powerful for deriving constraints on models of the galaxy population \citep[e.g., GALSBI][]{tortorelli_etal25_galsbi}, as well as on cosmological parameters \citep{Hahn2024_simbig}.
By combining high-resolution cosmological simulations and Bayesian inference techniques together with Diffsky, we aim to leverage the diverse measurements of contemporary galaxy surveys to derive cosmological constraints from the nonlinear regime while jointly constraining the physics of galaxy formation.

%%%%%%%%%%%%%%%%%%%%%%%%%%%%%%%%%%%%%%%%%%%%%%%%%%
\section{Conclusions}
\label{section:conclusion}
In this paper, we have introduced Diffsky, a novel, differentiable model of the SEDs of cosmological populations of galaxies with a fully open-source implementation, \href{https://diffsky.readthedocs.io/en/latest/}{\texttt{diffsky.readthedocs.io}}. We have described the collection of ingredients in the Diffsky model, outlined our techniques for generating synthetic galaxy catalogs, provided a detailed description of our methodology for optimization and inference, and used example analyses to demonstrate the scientific potential of the modeling approach. The formulation of Diffsky enables multi-wavelength analyses of multiple galaxy surveys at once, including cross-correlations. In ongoing and future work, we plan to incorporate Diffsky into cosmological inference pipelines, with the ultimate aim of deriving joint constraints on cosmology and galaxy formation physics from multi-survey cross-correlations in the nonlinear regime. As we continue effort towards this broader goal, we are using Diffsky to generate mock galaxy catalogs that support the scientific community in a wide range of cosmology surveys, including DESI, LSST DESC, and Roman.

\vspace{10pt}

%%%%%%%%%%%%%%%%%%%%%%%%%%%%%%%%%%%%%%%%%%%%%%%%%%

\section*{Acknowledgements}

We thank Raul Angulo, Jonas Chaves-Montero, Katrin Heitmann, Alina Kiessling, Johannes Lange, Alexie Leauthaud, Daisuke Nagai, Jeff Newman, Risa Wechsler, and Andrew Zentner for useful discussions about Diffsky at various stages of development.
APH thanks Gwenifer Raymond for {\em Last Night I Heard the Dog Star Bark}.

This research has made use of NASA's Astrophysics Data System. This work made use of the IPython package \citep{PER-GRA:2007}; matplotlib, a Python library for publication quality graphics \citep{Hunter:2007}; Astropy, a community-developed core Python package for Astronomy \citep{2018AJ....156..123A, 2013A&A...558A..33A}; and NumPy \citep{harris2020array}.

We gratefully acknowledge use of the Bebop, Improv, and Swing supercomputers in the Laboratory Computing Resource Center at Argonne National Laboratory. Some of our computations were carried out with resources of the Argonne Leadership Computing Facility, a U.S. Department of Energy (DOE) Office of Science user facility at Argonne National Laboratory and is based on research supported by the U.S. DOE Office of Science Advanced Scientific Computing Research Program (ASCR).

The authors gratefully acknowledge the Gauss Centre for Supercomputing e.V. (www.gauss-centre.eu) and the Partnership for Advanced Supercomputing in Europe (PRACE, www.prace-ri.eu) for funding the MultiDark simulation project by providing computing time on the GCS Supercomputer SuperMUC at Leibniz Supercomputing Centre (LRZ, www.lrz.de). The Bolshoi simulations have been performed within the Bolshoi project of the University of California High-Performance AstroComputing Center (UC-HiPACC) and were run at the NASA Ames Research Center. We thank the HACC team for the suite of N-body simulations and higher-level data products that enable Diffsky mock catalogs. 

Work done at Argonne was supported under the DOE contract DE-AC02-06CH11357. A portion of this work was supported by the OpenUniverse effort, which is funded by NASA under JPL Contract Task 70-711320, ``Maximizing Science Exploitation of Simulated Cosmological Survey Data Across Surveys". We gratefully acknowledge support from NASA Grant 80NSSC24M0021, ``Project Infrastructure for the Roman Galaxy Redshift Survey".
AA acknowledges support from project PID2023-153229NA-I00 and PID2025-172756NB-C31 funded by MICIU/AEI/10.13039/501100011033 and FEDER, UE. The project that gave rise to these results received the support of a fellowship from "la Caixa" Foundation (ID 100010434). The fellowship code is LCF/BQ/PI23/11970028.

The Diffsky source code used in this paper, the web-hosted documentation at \url{diffsky.readthedocs.io}, and this manuscript were written without direct contributions from an LLM. Claude Sonnet 4.6 was used to assist in interpreting error messages from supercomputing systems, to complement web search in reviewing the literature, and to provide supplementary documentation for using GitHub Actions as PR checks for continuous integration of Diffsky unit tests in various software environments. Claude Sonnet 4.7 was used to generate comments on an early draft, resulting in minimal changes. The typical use of LLMs in Diffsky development is for the LLM to propose high-level suggestions or references, with little to no direct contributions; any downstream changes to text or code are human-written.

\bibliographystyle{aasjournal}
\bibliography{bibliography}

\appendix
\counterwithin{figure}{section}

\section{Diffmerge model of satellite merging}
\label{appendix:merging}

Cosmological N-body simulations with substructure merger trees are the long-standing fundamental data product used by semi-analytic models (SAMs) to make theoretical predictions for large-scale structure cosmology. The Diffsky model from its inception was designed to work with specially prepared versions of substructure merger trees in which the history of every subhalo is tracked to $z=0$, regardless of whether the substructure algorithm determines the subhalo to have merged with its host. Systematic uncertainty in subhalo/satellite disruption and merging is a major challenge to models based on subhalo catalogs \citep[e.g.,][]{campbell_etal18_sham_crisis,vdb_ogiya_etal18_fact_or_fiction}, and as discussed below, the formulation of Diffsky has parameterized degrees of freedom to marginalize over this uncertainty.

In the data products created with contemporary merger tree codes such as {\tt Rockstar} \citep{behroozi_etal13_rockstar} and {\tt SUBFIND} \citep{springel_etal2001_subfind}, when a subhalo merges with its host at higher redshift, that subhalo does not have a ``tree root" that persists to $z=0;$ instead, the subhalo simply no longer appears in the merger tree, and tracking its assembly history requires walking backwards along the merger tree. This creates a scientific challenge for models of galaxies built directly on top of such merger trees, as well as a severe computational limitation for differentiable implementations with modern autodiff libraries. First, the disappearance of the object effectively hard-wires the merging of the subhalo into the prediction for the merging of the associated satellite galaxy. But predictions for galaxy clustering are highly sensitive to how satellite merging is modeled, and so the conflation of subhalo and satellite merging deprives the galaxy model of critical degrees of freedom needed to capture two-point clustering, and replaces this freedom with one of the most systematically uncertain aspects of the N-body data product. Second, autodiff libraries such as JAX were  designed for ``tensor calculations" in which the same set of operations can be vectorized across arrays of the same shape. Walking merger trees backwards in time does not fit into this computational model: different merger trees have different length, and JAX has limited support and poor performance for the nested control flow algorithms needed to walk the merger tree. Galaxy models such as SAMs and UniverseMachine address the scientific challenge with ``orphan" recipes that extend the life of merged/disrupted subhalos beyond the redshift of their disappearance from the merger tree, but these recipes do not ameliorate the computational challenge of walking merger trees with autodiff libraries.

In Diffsky, we confront these difficulties by building the model on top of an alternative formulation of subhalo merger trees that is becoming more widely available with modern codes. 
In recent years the HACC N-body code \citep{HACC2016} developed the ``core-tracking" technique \citep{Sultan2021,Korytov2023,Souza2025}, in which conventional subhalo finding is eschewed entirely, and instead the code tracks the history of subhalo ``cores": the 50 particles closest to the potential center of the subhalo at the time of infall. In HACC, the core particles are then tracked to $z=0,$ so that there exists a tree root for every object ever identified by the halo finder, and the main progenitor of every such root has exactly the same length.  A comparable adaptation to substructure tracking was introduced in \citet{diemer_etal24_ghosts}, in which ``subhalo ghosts" are tracked to $z=0,$ with output hdf5 data stored in a comparable layout \citep{diemer_2020_splashback_catalogs}. A custom run of the UniverseMachine code also enables the creation of an analogous dataset (see below).

\begin{figure}
\includegraphics[width=\columnwidth]{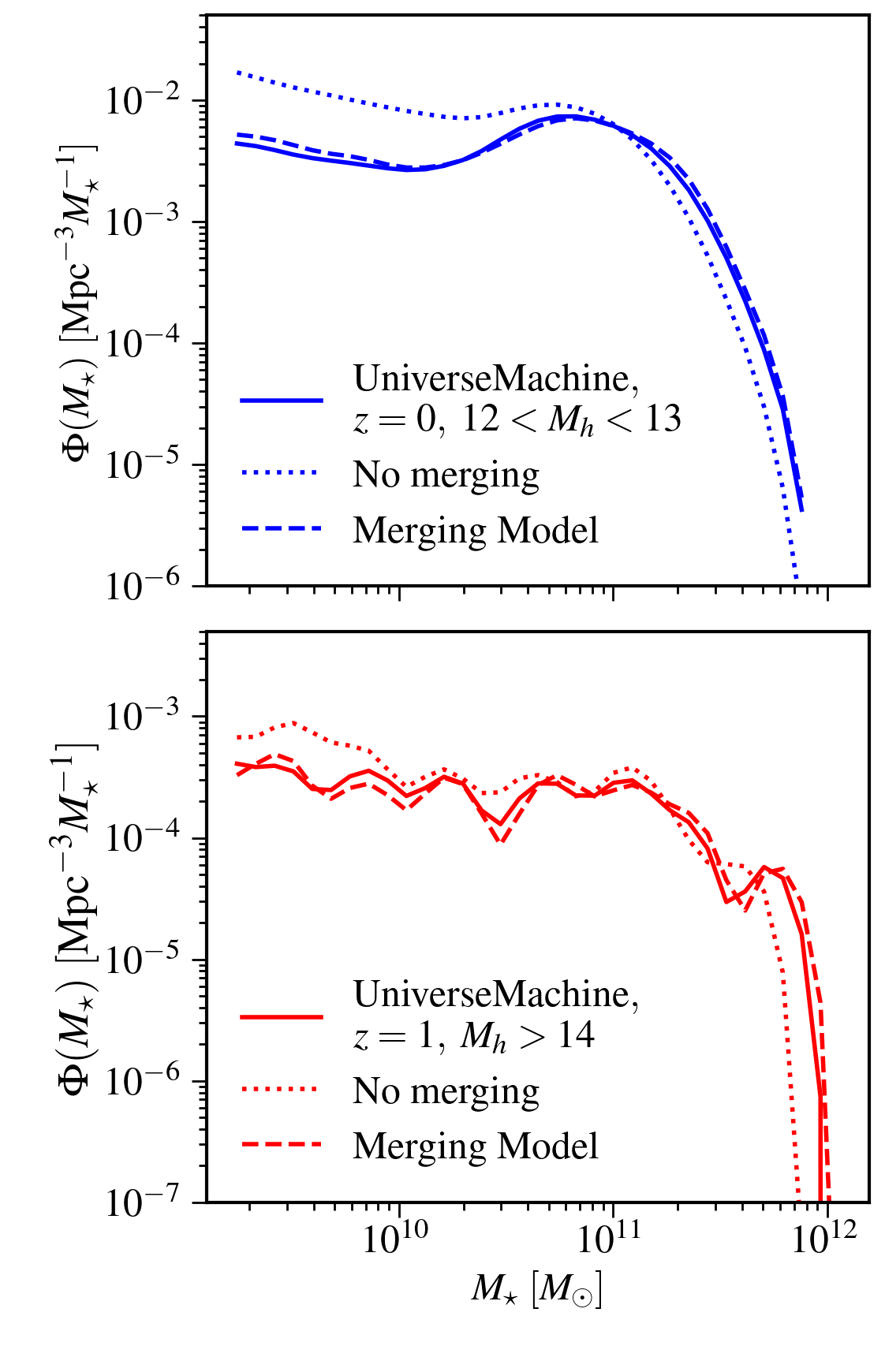}
\caption{Conditional stellar mass functions at $z=0$ (top) and $z=1$ (bottom), for host halos between $10^{12}$ and $10^{13}$ solar masses (top) and host halos above $10^{14}$ solar masses (bottom). Solid lines show the target conditional stellar mass functions from \um, dotted lines show the ``No Merging" versions, and dashed lines show the results after applying Diffmerge.}
\label{fig:csmf}
\end{figure}

By formulating Diffsky based on uniform-length substructure trees, our predictions require an additional ingredient that models the merging of satellites, Diffmerge. The formulation of Diffmerge was designed and validated using two versions of \um galaxy catalogs: the default model in which the stellar contents of a satellite galaxy are deposited into the central galaxy when its mass falls below some threshold,\footnote{In detail, the merging threshold in \um is based on $v_\mathrm{max} / v_\mathrm{peak},$ the ratio of the maximum circular velocity $v_\mathrm{max}$ at the present-day divided by its peak historical value.} and a ``no-merging" version in which satellite merging is turned off entirely (i.e., this threshold is set to zero, and thus satellite galaxies retain their stellar contents to $z=0.$)
We used these two versions of \um to stress-test the flexibility of our own formulation: our goal was to reproduce the conditional stellar mass function seen in \um by applying Diffmerge to the ``no-merging"  version of \um.
In general, the ``no-merging"  version of \um has too many low mass galaxies and too few high mass galaxies relative to the real Universe;
this discrepancy with observations depends on both redshift and host halo mass.
In Figure~\ref{fig:csmf} we show an example of the conditional stellar mass function at $z=0$ (top) and at $z=1$ (bottom), for host halos between $10^{12}$ and $10^{13}$ solar masses (top) and host halos above $10^{14}$ solar masses (bottom).
Solid lines show the target conditional stellar mass functions from the default \um model; dotted lines show the ``no-merging"  versions; dashed lines show the results after applying Diffmerge to the no-merging model.
The difference between the dotted and solid lines shows the effect that galaxy merging has on the conditional stellar mass function, and the agreement between the dashed and solid lines demonstrates that Diffmerge is able to model this effect by merging satellite galaxies into their central galaxies where appropriate.

As outlined in \S\ref{subsec:diffmerge}, the fundamental quantity modeled by Diffmerge is $\pmerge(t),$ which we parameterize with a sigmoid:
\begin{equation}
\pmerge = P_{\mathrm{min}} + \frac{P_{\mathrm{max}} - P_{\mathrm{min}}}{1 + \exp({-k_{\mathrm{infall}} (t - t_0)})},
\end{equation}
where $P_{\mathrm{min}}$ is the minimum merging probability, $P_{\mathrm{max}}$ is the maximum merging probability, $k_{\mathrm{infall}}$ is the rate at which $\pmerge(t)$ increases over time (i.e., the slope of the sigmoid), $t_0$ is the midpoint of the sigmoid, and $t$ is the time of observation in units of Gyr.
The midpoint $t_0$ should indicate the time at which the merging probability first becomes non-zero, which on physical grounds should occur strictly after the infall of the subhalo, and so we define $t_0$ to be $t_{\mathrm{infall}} + \tau_{\mathrm{delay}}$.
Because this midpoint should have a value of $\pmerge = 0$, we set $P_{\mathrm{min}} = -1$.
Then, to ensure that the merging probability will never be negative, we use a sigmoid to bound the output so that $\pmerge = [0,P_{\mathrm{max}}]$, where $P_{\mathrm{max}}$ is a free parameter bounded between 0 and 1.

The delay time between subhalo infall and satellite merging is defined by a sigmoid that depends on the mass of the host halo at the time of infall,
\begin{equation}
\label{eq:tdelay}
\tau_{\mathrm{delay}} = T_{\mathrm{min}} + \frac{T_{\mathrm{max}} - T_{\mathrm{min}}}{1 + \exp({-k_{\mathrm{T}} (m_{\mathrm {host,infall}} - m_\mathrm{host,crit})})},
\end{equation}
where in Eq.~\ref{eq:tdelay} we use the lowercase variable $m_{\rm halo}$ to denote $\log_{10}M_{\rm halo}$.
Subhalos that fall into massive hosts have a longer delay time before they can begin merging, while subhalos that fall into smaller hosts can start merging sooner.
$T_{\mathrm{min}}$ and $T_{\mathrm{max}}$ are free parameters bounded between 0 and 14 Gyr; $k_{\mathrm{T}}$ is a free parameter bounded between 0 and 10; and $m_{\mathrm{host,crit}}$ is a free parameter bounded between 8 and 16.

The rate at which the merging probability increases over time, $k_{\mathrm{infall}}$, is a sigmoid that depends on the infall time of the subhalo:
\begin{equation}
k_{\mathrm{infall}} = k_{\mathrm{min}} + \frac{k_{\mathrm{max}} - k_{\mathrm{min}}}{1 + \exp({-k_{\mathrm{k}} (t_{\mathrm{infall}} - t_\mathrm{crit})})}.
\end{equation}
Subhalos that infall at high redshift quickly reach their maximum merging probability, whereas subhalos that infall at low redshift take more time to merge.
In other words, for subhalos that infall early, a high percentage of these satellite galaxies merge very quickly, whereas for subhalos that merge later, the percentage of their satellites that merge increases gradually.
The quantities $k_{\mathrm{min}}, k_{\mathrm{max}},$ and $ k_k$ are free parameters that are bounded between 0 and 10.
The transition time between rapid merging and gradual merging is defined by $t_\mathrm{crit}$.
In \um, satellite galaxies in less massive subhalos seem to experience this rapid merging over a longer baseline of time, whereas massive subhalos only undergo a short period of rapid merging in the very early Universe before they transition to more gradual merging.
Thus, $t_\mathrm{crit}$ is a sigmoid that depends on the mass of the subhalo at the time of infall:
\begin{equation}
t_{\mathrm{crit}} = t_{\mathrm{min}} + \frac{t_{\mathrm{max}} - t_{\mathrm{min}}}{1 + \exp({-k_{\mathrm{t}} (m_{\mathrm {sub,infall}} - m_\mathrm{sub,crit})})}.
\end{equation}
$t_{\mathrm{min}}$ and $t_{\mathrm{max}}$ are free parameters that are bounded between 0 and 14, $k_t$ is a free parameter bounded between 0 and 20, and $m_\mathrm{sub,crit}$ is a free parameter bounded between 6 and 16.

During the development of Diffmerge, we found that it was not possible to achieve the level of agreement with \um shown in Figure~\ref{fig:csmf} if satellite galaxies were only permitted to {\em directly} merge with their {\em ultimate} central galaxy, i.e., the central galaxy of the most massive host. The root of this shortcoming traced to the inability to increase the mass of {\em satellite} galaxies via direct-to-ultimate-host merging alone; this formulation could produce very massive central galaxies, but not enough massive satellite galaxies, particularly at higher redshift.
To address this shortcoming, we implemented two successive rounds of merging: if a satellite resides within a {\em sub}-subhalo, then we first calculate the probability that at time $t_\mathrm{obs}$ the satellite merged with the galaxy of its {\em immediate} parent halo. Of course, the galaxy in the immediate parent halo is itself a satellite within the larger {\em ultimate} host halo, and so we subsequently calculate the probability that the galaxy in the immediate parent halo merged with the central of the ultimate host; in this second round of merging, the mass brought in by first round is included in the total stellar mass deposited into the central of the ultimate host. In principle, the same algorithm we used to incorporate the merging of satellites in sub-subhalos could be applied again to capture the effect of sub-sub-subhalo merging, although in practice we found that this additional level of complexity was not needed in order to achieve the level of agreement shown in Figure~\ref{fig:csmf}. Based on extensive experimentation with Diffmerge, we consider it likely that other effects not captured in this formulation are more significant than third-order subhalos, such as orbit-dependent merging \citep[as in codes such as SatGen,][]{jiang_etal2021_satgen1}, and effects from a baryon-modified potential \citep[e.g.,][]{garrison_kimmel_etal17_not_so_lumpy,nadler_etal18,green_etal22_satgen2}. We relegate the investigation of these and other related effects to future work.

Although Fig.~\ref{fig:csmf} is a promising demonstration of the flexibility of the Diffmerge model, the development and validation of Diffmerge is an ongoing effort. Recent analyses of {\tt Rockstar}-identified subhalos \citep{mansfield_etal24_symfind} indicate that numerical/systematic errors in subhalo tracking may be large enough to impact Diffmerge analyses of satellite merging, and so a natural followup effort would be to repeat these validation exercises using UniverseMachine run on merger trees identified with different methods, and to compare the results. Recent advances in halo finding due to using more physics-based definitions of the halo boundary \citep{diemer_2022_dynamics_based_halos1,garcia_etal23_better_way,richardson_etal26_strawberry_halo_finder} may also impact downstream galaxy catalogs produced with Diffsky, and exploring how these differences may impact Diffsky parameter inference is also well-motivated future work.
A computational advantage of the core-tracking algorithm is its simplicity to implement on-the-fly in GPU-parallel N-body computations, enabling HACC to produce substructure merger trees for multi-Gpc N-body simulations such as Last Journey \citep{LastJourney}, and even multi-Gpc hydro simulations such as Frontier-E \citep{frontiere_etal25}. The availability of substructure merger trees in survey-scale simulations enables Diffsky to generate large cosmological volumes of synthetic galaxies with detailed SED modeling; with continued progress on building scalable implementations of recent advances in substructure tracking, comparable survey-scale Diffsky catalogs could be generated based on alternative tracking algorithms, e.g., {\tt SPARTA} \citep{diemer_2017_sparta_algo}, {\tt SYMFIND} \citep{mansfield_etal24_symfind}; see \citet{hayes_etal26_oasis_halo_finder} for recent progress along these lines.

\section{Parameter optimization methodology}

\label{appendix:opt_details}

As outlined in \S\ref{section:model_overview}, Diffsky is a parametric model of the galaxy--halo connection described by $\psipdfgalhalo,$ the ``galaxy--halo PDF": the probability that a dark matter halo with properties $\thetahalo$ hosts a galaxy with properties $\thetagal.$ The parameters $\psigal$ control the shape of the galaxy--halo PDF, such that Diffsky models with different parameters $\psigal$ make different predictions for the observed galaxy population. The observations we use to optimize $\psigal$ in this paper are all measured in terms of N-dimensional histograms of galaxy colors and magnitudes. In this appendix, we describe the computational techniques behind the gradient descent calculations we use to optimize $\psigal$. We begin in \ref{subsec:diffhist1d} by using a simple empirical model of the galaxy--halo connection to introduce the core ideas underlying differentiable predictions for histogram-based summary statistics, and in subsequent sections we introduce successively more complex aspects of our optimization techniques.

\subsection{Differentiable histograms with a stellar-to-halo-mass relation model}
\label{subsec:diffhist1d}
Consider a parametric model of the stellar-to-halo-mass relation (SHMR), $\MstarMhpdf,$ defined by a scaling relation $\langle\Mstar\vert\Mh\rangle,$ with lognormal scatter, $\sigma.$ The model parameters $\Psi$ control the shape of the scaling relation and level of scatter; the parameters $\Psi$ can be optimized by generating predictions for the stellar mass distribution of galaxies based on some input halo population, and comparing the predictions to some target distribution measured in observational data. This is one of the most widely used forms of the galaxy--halo connection \citep[e.g.,][]{moster_etal13,Behroozi2013}, and so the material in this section both introduces some of the key ideas behind differentiable summary statistics, as well as contextualizes Diffsky in terms of long-standing approaches to modeling the galaxy--halo connection.

When constraining models of the SHMR with observations of the stellar mass function, $\Phi(\Mstar),$ one typically makes measurements and predictions for $\Phi(\Mstar)$ based on histogram counts $N_j$ defined in terms of $\{\Mstar^j\},$ a set of hard-edged bins in stellar mass:
\beq
\label{eq:nj_mstar_integral} \\
	N_j=\int\dMh\dndMh\int\dMstar\MstarMhpdf\cdot\Theta_j(\Mstar)\nonumber,
\eeq
where $\dndMh$ is the halo mass function, and $\Theta_j(\Mstar)$ is a tophat function equal to unity when $\Mstar^{j}\leq\Mstar\leq\Mstar^{j+1},$ and 0 otherwise.

To evaluate Eq.~\ref{eq:nj_mstar_integral} numerically, we first discretize the integral over halo mass into a finite sum over halo mass elements $\Mhi$:
\beq
\label{eq:nj_mstar_sum}
	N_j&=&\sum_i\Delta\Mhi\cdot\dndMhi\int\dMstar\MstarMhipdf\cdot\Theta_j(\Mstar)\nonumber\\
	N_j&\equiv&\sum_i\whi\int\dMstar\MstarMhipdf\cdot\Theta_j(\Mstar),
\eeq
where $\whi\equiv\Delta\Mhi\cdot\dndMhi$ is the {\em halo abundance weight} for discrete element $i$, which can be calculated with an analytical model for $\dndMh,$ or via a lookup table computed numerically from a simulation. The Diffhalos library \citep{Zacharegkas2026} includes differentiable implementations of the (sub)halo mass function that can be used to calculate $\dndMh$ with JAX. Alternatively, when calculating $N_j$ based on a population of halos in an N-body simulation, the abundance of halos in the simulation can be treated as a statistical sampling of $\dndMh,$ in which case $\whi$ is unity for all $i$.

In the limit of a large sample of discrete elements $i$, the PDF convolution in Eq.~\ref{eq:nj_mstar_sum} can be evaluated numerically by the standard Monte Carlo technique of drawing a single value $\Mstari$ from $\MstarMhipdf$ for each halo. Since  $\Theta_j(\Mstari)$ can only take on values of $0$ or $1,$ depending on whether $\Mstari$ falls within the boundaries of bin $j$, the stellar mass integral in Eq.~\ref{eq:nj_mstar_sum} collapses and the calculation reduces to a single histogram:
\beq\label{eq:nj_mstar_integral_simgals}
	N_j=\sum_i\whi\cdot\Theta_j(\Mstari).
\eeq

In the differentiable calculation of Eqs.~\ref{eq:nj_mstar_sum}, we replace the tophat function $\Theta_j(\Mstar)$ with $\mathcal{K}(\Mstar)$, a unit-normalized kernel function:
\beq\label{eq:mstar_weightsnj_simgals}
	N_j&=&\sum_i\whi\cdot\wstarij\\
	\wstarij &\equiv& \int_{M_{j}}^{M_{j+1}}\dMstar\mathcal{K}(\Mstar\vert\Mstari,\sigma_j)\nonumber
\eeq
The kernel function $\mathcal{K}(\Mstar)$ in Eq.~\ref{eq:mstar_weightsnj_simgals} is responsible for transforming our hard-edged histogram into a {\em soft histogram}; we select a kernel function with a simple, differentiable expression for its cumulative integral, such as a Gaussian centered at $\Mstari$ with width $\sigma_j,$ or a triweight function.\footnote{See Appendix E of \citet{hearin_etal21_shamnet} for further technical discussion of triweight smoothing kernels.} The kernel function effectively smoothes the predicted value of $\Mstari$ by a tunable level that is typically set by the width of the stellar mass bin (further technical details about binning and kernel widths are discussed later in this appendix). Intuitively, the continuously-valued {\em stellar mass weight} $0\leq\wstarij\leq1$ represents the fractional contribution of $\Mstari$ to stellar mass bin $j.$ 
 
Even though binning kernel-smoothed data discards fine-grained information, a computational advantage of histogram-based likelihood functions is that they are straightforward to parallelize: the sum in Eq.~\ref{eq:mstar_weightsnj_simgals} can naturally be decomposed into groups of halos that are distributed to independent ranks, which allows each rank to process its contribution to $N_j$ independently. Critically, the same data parallelism also applies to {\em gradients} of the predicted histograms: 
\beq\label{eq:parallel_sum}
\partial N_j/\partial\Psi = \sum_i \whi\cdot\partial\wstarij/\partial\Psi.
\eeq
This decomposition makes it straightforward to leverage large supercomputing resources to run parallel gradient descents. Computations of gradients in autodiff libraries can be very memory intensive, and the decomposition in Eq.~\ref{eq:parallel_sum} circumvents the need to directly compute {\tt jax.grad} of the histogram of the entire population; instead, each independent compute node need only compute the sum of per-object gradients for the subset of the halos assigned to the node; finally, a collective operation with MPI can then calculate $\partial N_j/\partial\Psi$ by summing each node's contribution to the gradient of the histogram.
As part of the effort to optimize Diffsky, we have developed a dedicated software library, Diffopt \citep{Pearl2024}, that handles the parallel propagation of gradients of the histogram-based likelihoods discussed here.

\subsection{Differentiable histograms with Diffsky}
\label{subsec:diffhist_diffsky}

In Appendix~\ref{subsec:diffhist1d}, we used a simple model of the stellar-to-halo-mass relation (SHMR) to illustrate some of the key techniques underlying differentiable predictions of models of the galaxy--halo connection. Several aspects of these methods require generalization in order to apply them to optimize Diffsky:
\ben
	\item Whereas the galaxy--halo PDF of the SHMR is unimodal (i.e., a lognormal distribution), in Diffsky the galaxy--halo PDF is multi-modal, and so care must be taken to properly calculate the weights in a differentiable fashion.
	\item For Diffsky, the integral over halo mass in Eq.~\ref{eq:nj_mstar_integral} must be carried out over ${\rm d}\thetahalo,$ rather than ${\rm d}\Mhalo,$ requiring a model of $\dndhalo$.
	\item When constraining the SHMR with the stellar mass function, the predictions are made in terms of 1-dimensional histograms. Diffsky is constrained by generalized color--magnitude diagrams across redshift, which are computed in terms of N-dimensional histograms.
\een
We discuss these issues in turn in the remainder of this appendix.

\subsubsection{Differentiable models of multi-model PDFs}
To understand the difference between fitting a uni-modal vs multi-modal PDF model, consider a toy example of a double Gaussian:
\beq\label{eq:doublegauss} \\
	\mathcal{N}_2(x) \equiv f_{1}\mathcal{N}(x\vert\mu_1,\sigma_1)+(1-f_1)\cdot \mathcal{N}(x\vert\mu_2,\sigma_2)\nonumber,
\eeq
where $\mathcal{N}(x\vert\mu,\sigma)$ is a Gaussian distribution centered at $\mu$ with variance $\sigma,$ and $f_1$ is the relative abundance of the first population relative to the second. The conventional Monte Carlo method for calculating a stochastic realization of $\mathcal{N}_2(x)$ proceeds as follows:
\ben
 \item Draw a random variable $u$ from the unit interval.
 \item If $u<f_1,$ draw $x$ from the normal distribution $\mathcal{N}(x\vert\mu_1,\sigma_1);$ otherwise draw $x$ from $\mathcal{N}(x\vert\mu_2,\sigma_2)$.
 \item Compute a standard histogram $P(x)$ with hard-edged bins on the variable $x.$
\een
Even though $P(x)$ converges to $\mathcal{N}_2(x)$, this algorithm is not differentiable with respect to parameters that control $f_{1},$ because a stochastic process is used to generate predictions with the correct relative abundance of the two populations. One way to address this issue is with a more gradient-friendly algorithm:
\ben
 \item Draw a random variable $x_1$ from the normal distribution, $\mathcal{N}(x\vert\mu_1,\sigma_1),$ and compute its soft histogram, $P_1(x).$
 \item Draw a separate variable $x_2$ from the normal distribution, $\mathcal{N}(x\vert\mu_2,\sigma_2),$ and compute its soft histogram, $P_2(x).$
 \item Define $P(x)\equiv f_1P_1(x) + (1-f_1)\cdot P_2(x).$
\een
The second algorithm produces a statistically consistent $P(x)$ as the first, but the second algorithm has smooth gradients with respect to parameters controlling $f_1.$ See \url{diffsky.readthedocs.io} for a tutorial about fitting multi-modal distributions with JAX.

The galaxy--halo PDF in Diffsky, $\pdfgalhalo,$ has three modes, ``main sequence", ``quenched", and ``bursting". The first two modes originate in the PDF of galaxy SFH modeled by DiffstarPop, $\pdfgalsfhhalo,$ which is a bimodal Gaussian; in the third mode, the galaxy SFH includes a recent or ongoing burst (see \S\ref{subsec:sfh} for details). When making differentiable predictions for photometry, we compute three separate magnitudes for each galaxy, one for each SFH mode; the final histogram predicted by the model is thus calculated via a weighted sum of three separate histograms; if $F_{\rm q}$ is the quenching probability, and $P_{\rm burst}$ is the probability of a burst, then the weights of these three SFH modes are:
\begin{equation}
\begin{aligned}
w_{\rm q}       &= F_{\rm q}, \\
w_{\rm ms}    &= (1 - F_{\rm q})\,(1 - P_{\rm burst}), \\
w_{\rm burst} &= (1 - F_{\rm q})\,P_{\rm burst}
\end{aligned}
\end{equation}

As discussed in Appendix~\ref{appendix:merging}, the SEDs of central galaxies in Diffsky include contributions from merging satellites.  When computing differentiable photometry, satellites have a continuously-valued $\pmerge(t)$ that defines the probability at time $t$ that the satellite deposits its stellar mass and SED into its associated central. To account for this effect in differentiable photometry, each of the weights defined above, $w_{\rm q},$ $w_{\rm ms},$ and $w_{\rm burst},$ are multiplied by $(1-\pmerge),$ and a fraction $\pmerge(t)$ of the mass/SED of the satellite is transferred to the central.

\subsubsection{Generalized halo mass functions}
In this section, we consider how to generalize predictions for differentiable histograms of stellar mass $\Mstar$ for a halo population defined by $\thetahalo,$ rather than defined by mass alone. The calculation is essentially the same as in Eq.~\ref{eq:nj_mstar_integral}, but for a higher-dimensional generalization of the halo mass function:
\beq\label{eq:nj_counts_mstar_theta_integral}\\
	N_j=\int\dthetahalo\dndthetahalo\int\dMstar\Mstarthetapdf\cdot\Theta_j(\Mstar)\nonumber.
\eeq
Again we discretize the integral over halos, draw a single value $\Mstari$ from $\Mstarthetaipdf$ for each halo, and replace the tophat function with a smoothing kernel:
\beq\label{eq:nj_counts_mstar_theta_sum}
	N_j&=&\sum_i\whi\cdot\wstarij\nonumber\\
	\whi &\equiv&\Delta\thetahaloi\cdot\dndthetahaloi\\
	\wstarij &\equiv& \int_{M_{j}}^{M_{j+1}}\dMstar\mathcal{K}(\Mstar\vert\Mstari,\sigma_j)\nonumber
\eeq
The halo abundance weights $\whi$ are equal to unity when using a halo population taken directly from an N-body simulation; the \diffhalos library provides a memory-efficient halo lightcone generator that calculates $\whi$ for a quasi-Monte Carlo realization of the halo population. In Appendix~\ref{appendix:diffhalos}, we give an overview how halo abundance weights are calculated by \diffhalos.

\subsubsection{Differentiable predictions of N-dimensional photometry}
\label{subsec:ndimphot}
Mathematically, the generalization of Eq.~\ref{eq:nj_counts_mstar_theta_sum} to the higher-dimensional space of photometry is straightforward: the integration variable simply becomes ${\rm d}\vec{m},$ an N-dimensional vector over the predicted photometry bands,
\beq\label{eq:mag_weightsnj_simgals}
	N_j&=&\sum_i\whi\cdot\wphotij\\
	\wphotij &\equiv& \int_{\vec{m}_{j}}^{\vec{m}_{j+1}}{\rm d}\vec{m}\mathcal{K}(\vec{m}\vert\vec{m}_{i},\Sigma_j)\nonumber,
\eeq
where $\mathcal{K}(\vec{m})$ is an N-dimensional Gaussian-like smoothing kernel, 
and the weight $\wphotij$ represents the contribution of $\vec{m}_i$ to photometry bin $j.$
In practice, this multi-dimensional generalization introduces numerous computational challenges that require specialized treatment in order for the calculation to remain tractable.

First, the location of the bin centroids ${\rm d}\vec{m_j}$ used to define the N-dimensional histogram has a large impact on the effectiveness of the gradient descent. Naively selecting linearly-spaced bins in each dimension quickly leads to impractically large numbers of bins. We have explored numerous strategies for selecting a small number of bins that carry high information content. The photometry of a random subsample of observed galaxies can be used to define the mid-point of each bin; a machine learning algorithm such as kernel density estimation can be trained to approximate $P(\vec{m})$ of observed galaxies, and then draws from this PDF can be used as bin centers; a rectangular box enclosing the observed photometry can be used as the bounds of a space-filling design such as a latin hypercube or Sobol sequence that defines the bin centers. 

The {\em width} of the N-dimensional bins is another important technical detail that significantly impacts the quality of the likelihood analysis: bins that are too narrow are typically empty (especially in $N\gtrsim3$ dimensions), which can result in a large number of bins with zero contribution to the gradient; bins that are too wide wash out information about the target photometry, and can result in a gradient descent that converges to a model that poorly represents the data. We have found it beneficial to use finer bins in regions of photometry space that are densely populated with observed galaxies, and coarser bins in regions where galaxies are absent. We also note that the optimal width of the bins is closely connected to the characteristic smoothing scale of the kernel, which should typically be selected to be $\sim2-4x$ smaller than the bin width.

The dimensionality of the target histograms is another important consideration. Predicting number densities in the space of {\em ugrizyJHK} photometry is considerably more challenging than fitting 3-4 dimensions at a time. This challenge is both a physical one (a high-quality model is needed), and a purely computational one (target bins in higher dimensions become more numerous, and most are empty). One strategy for addressing this issue that we have found to be effective is to construct histograms from lower-dimensional subspaces of the target photometry. As a simple example, some subset of the bins occupy a 4-dimensional space {\em ugri}, another subset occupies {\em rizy}, and another subset occupies {\em yJHK}; in this way, the full wavelength range of the target photometry space informs the likelihood, but the target histograms are calculated in a lower-dimensional subspace.

Even with an optimal choice of target bins, gradient descent in a high-dimensional parameter space is challenging, and benefits considerably by adapting many of the same techniques that are used to optimize contemporary neural networks. We use ``stochastic mini-batching" to help break out of local minima: we typically walk $\sim100$ steps down the gradient before selecting a new random sample of dark matter halos used to make the predictions, and/or a new random subsample of target photometry bins. We use annealing techniques to first identify a coarse fit before refining the model; for example, early stages of a gradient descent may begin with coarse bins and a broad smoothing kernel, and later stages use progressively finer-binned target number densities. We have similarly explored using likelihood functions constructed from low-dimensional subspaces in early stages of a gradient descent, and then switching to in higher-dimensional bins later in the fit. Similar annealing strategies are also applicable to the parameter space of the model: we often begin by optimizing subsets of the model parameters at a time, before proceeding to jointly varying all of the parameters at once.

In our experience optimizing Diffsky, fine-tuning a likelihood analysis using the techniques outlined above requires considerable experimentation, and in detail the optimal analysis choices can vary depending on the combination of datasets.

\section{Overview of Diffhalos}
\label{appendix:diffhalos}
The \diffhalos library implements an algorithm for generating a cosmologically representative sample of dark matter host halos, and their subhalos, with masses in the range $(M_{\rm min}, M_{\rm max}),$ occupying a lightcone spanning $(z_{\rm min},z_{\rm max}).$ Once a lightcone of (sub)halos with masses $\Mhalo$ and redshift $z$ has been generated, a separate ingredient in the library is used to assign diffmah parameters $\thetahalo,$ thereby endowing them with a mass assembly history (MAH). We review these techniques in this section, and refer the reader to \citet{Zacharegkas2026} and the publicly available source code \href{https://diffhalos.readthedocs.io/en/latest/}{\texttt{diffhalos.readthedocs.io}} for further details.

Generating a lightcone of halos with the appropriate abundance is essentially an exercise in {\em inverse transformation sampling}, a numerical technique for drawing Monte Carlo realizations of a one-dimensional distribution, $X.$ If $F(<x)=u$ is the cumulative distribution function (CDF) of $X,$ with inverse $F^{-1}(u)=x,$ then a statistical realization of $X$ can be generated by drawing uniform random numbers on the unit interval, $0<u<1,$ and then evaluating $F^{-1}(u)=x$ for each draw. The inverse CDF can either defined analytically for special distributions, or otherwise defined numerically from a lookup table.

The \diffhalos algorithm for generating a halo sample defined by two variables, $\{z, \Mhalo\},$ proceeds in two steps. First, we calculate the redshift distribution $n(z)$ for halos in the given mass and redshift range, and we use inverse transformation sampling to draw a value of $z$ for every halo in the sample. Second, we calculate the inverse of the cumulative halo mass function, $\nhalocuml(>\Mhalo,z),$ and use inverse transformation sampling to draw a value of $\Mhalo$ for every halo. We outline this two-step algorithm below.

Consider a subvolume of our cosmological lightcone defined by a thin shell at redshift $z$ with width $\dz.$ For a sample of dark matter halos with masses in the range $(M_{\rm min}, M_{\rm max}),$ we can calculate the number of halos in the shell, $\nshell,$ by evaluating the cumulative halo mass function:
\beq\label{eq:nshell}
\\
\nshell(z)\propto \nhalocuml(>M_{\rm min},z) - \nhalocuml(>M_{\rm max}, z),\nonumber
\eeq
where the constant of proportionality is determined by $\dz,$ and cosmological parameters $\thetacosmo.$ The \diffhalos library includes a differentiable fitting function for $\nhalocuml(>\Mhalo,z\vert\theta_{\rm cosmo})$ as a function of cosmological parameters $\theta_{\rm cosmo};$ we use this function to build a lookup table, $\{\zi,\nshelli\},$ for a collection of redshift shells that spans $(z_{\rm min},z_{\rm max}).$ If we normalize this table by $\nhtot,$ the total number of halos in the lightcone, the result is a numerical estimate of the CDF of the redshift distribution of the halo sample, which is the quantity needed by inverse transformation sampling to draw a redshift for each halo in the sample. In the Monte Carlo version of the lightcone generator, we draw $\nhtot$ uniform randoms from the unit interval, and interpolate the normalized lookup table to assign a value of $z$ to each draw. Finally, to assign $\Mhalo$ to an individual halo at redshift $z,$ we build a lookup table $\{\Mhaloi, \nhalocuml(>\Mhaloi,z)\}$ on a grid of halo masses, and use inverse transformation sampling to map $\Mhalo$ onto a new uniform random draw for each halo; {\tt jax.vmap} enables a straightforward, bin-free implementation of the $\Mhalo$-assignment.

In the quasi-Monte Carlo (QMC) version of the algorithm, rather than drawing masses and redshifts for each one of the $\nhtot$ halos in the lightcone, instead we begin by generating a sample of $\ngrid$ halos with masses and redshifts that {\em uniformly} span the range of the lightcone. (In detail, \diffhalos implements a dithered grid rather than uniform randoms for the QMC lightcone.) For each halo in the grid, we define an {\em abundance weight}, $\whalo,$ which are proportional to the {\em differential} halo mass function, calculated with \diffhalos through application of {\tt jax.grad} on the fitting function for $\nhalocuml(>\Mhalo,z);$ the weights are normalized so that the $\whalo$-weighted sum of the grid equals $\nhtot.$ When optimizing Diffsky parameters, we typically use a QMC-generated lightcone with a few thousand halos. 

Once a sample of host halos with mass $\Mhalo$ and redshift $z$ has been defined on the lightcone, \diffhalos maps diffmah parameters $\thetahalo$ onto each halo. The \diffhalos library includes a normalizing flow for $P(\thetahalo\vert\Mh,z),$ which was trained to reproduce the statistical distributions of halo mass assembly histories (MAHs) in the Bolshoi-Planck simulation \citep{rodriguez_puebla_etal16}. The parameters $\thetahalo$ mapped onto each halo are scaled so that the MAH exactly equals $\Mhalo$ at redshift $z.$ A limitation of the current implementation of \diffhalos is that $\theta_{\rm cosmo}$-dependence is only captured through the halo mass function, but not in $P(\thetahalo\vert\Mh,z);$ in future work, this could be addressed by training a normalizing flow on a cosmological suite of simulated merger trees such as Aemulus-$\beta$ \citep{wang_etal26_hod_sham_vs_umachine}, or on a sample of trees generated by the Extended Press-Schechter formalism \citep[e.g.,][]{jiang_vdb_2014b}.

To include subhalos in the generated lightcone, we use a parameterized model in \diffhalos for the \textit{conditional cumulative subhalo mass function} (CCSHMF). The CCSHMF is the cumulative abundance of subhalos \textit{per individual host} in the lightcone as a function of $\mu \equiv \Msub / \Mhost$, the ratio between the subhalo mass $\Msub$ to the mass $\Mhost$ of its host; we denote this function as $\nsubcuml (>\mu \vert \Mhost)$.  We add subhalos to each host halo in the lightcone through application of inverse transformation sampling with $\nsubcuml(>\mu \vert \Mhost),$ again by numerically evaluating the inverse CDF via lookup-table interpolation. In the Monte Carlo version of the algorithm, {\em all} the subhalos in each host are generated. The QMC version generates only a fixed number of a subhalos per host (five by default), together with weights, $w_{\rm sub};$ the subhalo weights are proportional to the {\em differential} conditional subhalo mass function, calculated by applying {\tt jax.grad} to the fitting function used for the CCSHMF; the normalization of the subhalo weights is defined by the condition that the $w_{\rm sub}$-weighted sum of the grid equals the correct total abundance. Finally, the \diffhalos library also includes a normalizing flow to map $\thetahalo$ onto subhalos.

\section{Software}
\label{appendix:software}

The \diffsky python library is maintained in a public repository on GitHub, \url{https://github.com/ArgonneCPAC/diffsky}. The \diffsky dependency chain includes numerous other JAX-based libraries, such as \href{https://github.com/ArgonneCPAC/diffhalos}{\diffhalos}, \href{https://github.com/ArgonneCPAC/diffstar}{\diffstar}, and \href{https://github.com/ArgonneCPAC/dsps}{\dsps}. Publicly available Diffsky mocks are formatted with the \href{https://opencosmo.readthedocs.io/en/stable}{OpenCosmo} library \citep{wells_etal26_opencosmo}. We use conda-forge \citep{conda_forge_2015_zenodo_4774216} together with continuous integration with GitHub Actions to ensure these libraries remain mutually consistent with each other's latest release and main branch. Tutorials and a getting-started guide are available at \href{https://diffsky.readthedocs.io/en/latest/}{diffsky.readthedocs.io}.

\vspace{8pt}

\end{document}